\PassOptionsToPackage{table}{xcolor}
\documentclass[letterpaper]{article} 
\usepackage[preprint]{aaai2027}  
\usepackage[hyphens]{url}  
\usepackage{graphicx} 
\usepackage{natbib}  
\usepackage{caption} 
\usepackage{booktabs}
\usepackage{array}
\definecolor{effM}{HTML}{FFF3C4}
\definecolor{effL}{HTML}{FFB74D}
\usepackage{amsmath}
\newif\ifrevcolor \revcolorfalse
\ifrevcolor
  \newcommand{\rev}[1]{{\color{blue}#1}}
  \newcommand{\revg}[1]{{\color{green!50!black}#1}}
  \newcommand{\revp}[1]{{\color{violet}#1}}
  \newcommand{\revo}[1]{{\color{orange!80!black}#1}}
\else
  \newcommand{\rev}[1]{{#1}}
  \newcommand{\revg}[1]{{#1}}
  \newcommand{\revp}[1]{{#1}}
  \newcommand{\revo}[1]{{#1}}
\fi
\title{Right for the Wrong Reasons: Trivial Shortcuts in Audio Deepfake Datasets}
\author{Nicolas M. M\"uller\textsuperscript{\rm 1,2}, Piotr Kawa\textsuperscript{\rm 2,3}, Horia Cucu\textsuperscript{\rm 4}, Dan Onea\c{t}\u{a}\textsuperscript{\rm 4}, Adriana Stan\textsuperscript{\rm 5}, Aditya Tirumala Bukkapatnam\textsuperscript{\rm 2}, Piotr Syga\textsuperscript{\rm 3}, Pascal Debus\textsuperscript{\rm 1}}
\affiliations{\textsuperscript{\rm 1}Fraunhofer AISEC, Germany \quad \textsuperscript{\rm 2}Resemble AI, USA \quad \textsuperscript{\rm 3}Wroc\l{}aw University of Science and Technology, Poland\\ \textsuperscript{\rm 4}NUST POLITEHNICA Bucharest, Romania \quad \textsuperscript{\rm 5}Technical University of Cluj-Napoca, Romania\\nicolas.mueller@aisec.fraunhofer.de}
\begin{document}
\maketitle

\newcommand{\NumCorpora}{20}
\newcommand{\NumPPClips}{2.9M}
\newcommand{\EerDurFoR}{16.1\%}
\newcommand{\EerDurSONAR}{34.3\%}
\newcommand{\EerDurHAVDF}{27.0\%}
\newcommand{\EerDurODSS}{40.0\%}
\newcommand{\EerDurCFAD}{29.7\%}
\newcommand{\EerDurASVfive}{46.5\%}
\newcommand{\DurFoRSpoof}{2.3$\pm$0.8}
\newcommand{\DurFoRBona}{5.2$\pm$2.2}
\newcommand{\BandDurFoRLo}{0.8}
\newcommand{\BandDurFoRHi}{3.1}
\newcommand{\EerLufsFoR}{34.8\%}
\newcommand{\EerLufsITW}{36.5\%}
\newcommand{\EerLufsSONAR}{31.6\%}
\newcommand{\EerLufsWF}{37.4\%}
\newcommand{\EerLufsArA}{27.0\%}
\newcommand{\EerLufsADD}{27.6\%}
\newcommand{\EerLufsCFAD}{33.5\%}
\newcommand{\EerGendWF}{31.2\%}
\newcommand{\EerGendCFAD}{35.2\%}
\newcommand{\EerGendArA}{38.8\%}
\newcommand{\EerLeadRawMLAAD}{2.9\%}
\newcommand{\EerLeadRawArA}{16.2\%}
\newcommand{\EerLeadRawASVI}{22.9\%}
\newcommand{\EerTrailRawSONAR}{21.0\%}
\newcommand{\EerTrailRawEchoFake}{23.7\%}
\newcommand{\EerRatioRawASVxxi}{19.9\%}
\newcommand{\EerRatioRawDSD}{22.5\%}
\newcommand{\EerRatioRawASVI}{26.7\%}
\newcommand{\EerLeadTrimFoR}{24.4\%}
\newcommand{\EerTrailTrimSONAR}{27.8\%}
\newcommand{\EerRatioTrimDSD}{33.1\%}
\newcommand{\EerRatioTrimADD}{33.7\%}
\newcommand{\MeanRatioRaw}{36.4\%}
\newcommand{\MeanRatioTrim}{43.2\%}
\newcommand{\FlaggedThirtyFive}{15}
\newcommand{\DSDTailBona}{30\%}
\newcommand{\DSDTailSpoof}{5\%}
\newcommand{\EerDurDSD}{37.5\%}
\newcommand{\CVFprFour}{2.1\%}
\newcommand{\CVFprOne}{20.1\%}
\newcommand{\CVScoreFour}{2.7}
\newcommand{\CVScoreOne}{21.8}
\newcommand{\EFFprFour}{21.5\%}
\newcommand{\EFFprOne}{40.9\%}
\newcommand{\FoRSpoofDrift}{-6.1}
\newcommand{\FoRMissFour}{3.7\%}
\newcommand{\FoRMissOne}{9.0\%}
\newcommand{\WFSpoofDrift}{-6.1}
\newcommand{\WFMissFour}{1.6\%}
\newcommand{\WFMissOne}{6.9\%}
\newcommand{\numDatasetsProbedCommercial}{12}
\newcommand{\NumProbe}{12}
\newcommand{\NumProbeBona}{12}
\newcommand{\BonaDriftMin}{+2.5}
\newcommand{\BonaDriftMax}{+20.9}
\newcommand{\SpoofDriftNegMin}{-0.2}
\newcommand{\SpoofDriftNegMax}{-9.5}
\newcommand{\CFADSpoofDrift}{+8.4}
\newcommand{\ASVfiveFprFour}{10.4\%}
\newcommand{\ASVfiveFprOne}{21.9\%}
\newcommand{\FracTenFoR}{5\%}
\newcommand{\FracTenASV}{14\%}
\newcommand{\FracTenCV}{35\%}
\newcommand{\FracTenEF}{70\%}
\newcommand{\MixPaddedSpoof}{33\%}
\newcommand{\MixPaddedBona}{23\%}
\newcommand{\GendBinWorst}{44.2\%}
\newcommand{\GendBinWorstDS}{ReplayDF}
\newcommand{\GendBinWorstBonaMale}{37\%}
\newcommand{\GendBinWorstSpoofMale}{49\%}
\newcommand{\GendBinSecond}{45.4\%}
\newcommand{\GendScoreLSV}{26.3\%}
\newcommand{\GendBinLSV}{49.9\%}
\newcommand{\LSVBonaMale}{48.0\%}
\newcommand{\LSVSpoofMale}{48.1\%}
\newcommand{\LSVBandLo}{0.0014}
\newcommand{\LSVBandHi}{0.9987}
\newcommand{\LSVBandBona}{74\%}
\newcommand{\LSVBandSpoof}{27\%}
\newcommand{\EerContentSONAR}{9.0\%}
\newcommand{\EerStyleSONAR}{15.4\%}
\newcommand{\EerTopicSONAR}{10.4\%}
\newcommand{\EerContentFoR}{9.6\%}
\newcommand{\EerStyleFoR}{15.5\%}
\newcommand{\EerTopicFoR}{16.5\%}
\newcommand{\EerContentITW}{21.7\%}
\newcommand{\EerStyleITW}{30.5\%}
\newcommand{\EerTopicITW}{22.9\%}
\newcommand{\EerContentDSD}{19.3\%}
\newcommand{\EerStyleDSD}{37.3\%}
\newcommand{\EerTopicDSD}{34.4\%}
\newcommand{\EerContentWF}{43.7\%}
\newcommand{\EerStyleWF}{45.6\%}
\newcommand{\EerTopicWF}{44.5\%}
\newcommand{\EerContentODSS}{38.3\%}
\newcommand{\EerStyleODSS}{46.7\%}
\newcommand{\EerTopicODSS}{38.9\%}
\newcommand{\EerContentMLAAD}{46.4\%}
\newcommand{\EerStyleMLAAD}{47.4\%}
\newcommand{\EerTopicMLAAD}{46.4\%}
\newcommand{\EerContentEchoFake}{48.5\%}
\newcommand{\EerStyleEchoFake}{48.7\%}
\newcommand{\EerTopicEchoFake}{48.9\%}
\newcommand{\EerContentADD}{23.5\%}
\newcommand{\EerContentASVxxiDF}{27.2\%}
\newcommand{\EerStyleASVxxiDF}{30.9\%}
\newcommand{\EerTopicASVxxiDF}{28.2\%}
\newcommand{\EerContentCFAD}{30.3\%}
\newcommand{\ContentNumFlagged}{eight}
\newcommand{\NumTranscribed}{364{,}377}
\newcommand{\ContentControlLo}{38.3\%}
\newcommand{\ContentControlHi}{47.1\%}
\newcommand{\ComboSONAR}{4.2\%}
\newcommand{\ComboScalarsSONAR}{9.7\%}
\newcommand{\ComboFoR}{6.7\%}
\newcommand{\ComboScalarsFoR}{12.7\%}
\newcommand{\ComboDSD}{9.9\%}
\newcommand{\ComboScalarsDSD}{12.5\%}
\newcommand{\ComboMLAAD}{8.4\%}
\newcommand{\ComboScalarsMLAAD}{8.4\%}
\newcommand{\ComboITW}{17.3\%}
\newcommand{\ComboScalarsITW}{26.0\%}
\newcommand{\ComboASVxxiDF}{23.3\%}
\newcommand{\ComboScalarsASVxxiDF}{24.6\%}
\newcommand{\ComboArA}{14.6\%}
\newcommand{\ComboScalarsArA}{14.6\%}
\newcommand{\ComboCFAD}{19.8\%}
\newcommand{\ComboScalarsCFAD}{20.6\%}
\newcommand{\ComboNumSingleDigit}{four}
\newcommand{\WerRealLo}{2.0\%}
\newcommand{\WerRealHi}{11.7\%}
\newcommand{\WerMlaadReal}{6.1\%}
\newcommand{\WerMlaadSpoof}{25.4\%}
\newcommand{\WerWfReal}{3.7\%}
\newcommand{\WerWfSpoof}{4.8\%}
\newcommand{\EerContentMlaadAll}{31.4\%}
\newcommand{\ASVDetClean}{67--78\%}
\newcommand{\ASVDetFprFull}{21--24\%}
\newcommand{\ASVDetFprOne}{86--100\%}
\newcommand{\DurOverlapFoR}{32\%}
\newcommand{\FoRRealInBand}{34\%}
\newcommand{\FoRFakeLong}{5\%}
\begin{abstract}
Detectors of AI-generated speech are trained on public corpora of real and synthetic audio. Such corpora can contain \emph{shortcuts}: superficial properties, such as clip length or loudness that differ between real and fake recordings for reasons of data collection rather than speech synthesis. With these, a model can learn to predict classes correctly without actually understanding what synthetic speech sounds like. 

This paper shows that these shortcuts are reflected at three escalating levels of detector sophistication. (i)~Auditing \NumCorpora\ widely used corpora (\NumPPClips\ files), we find that \emph{trivial} single features (duration, silence, loudness or spoken content) correlate strongly with the label (real vs. fake) and allow much better-than-chance classification. (ii)~\emph{White-box} academic detectors (AASIST, TCM-ADD, Nes2Net) trained on a shortcut-affected corpus exhibit the behavior predicted by its duration shortcut: truncating bona~fide test speech drives false positives up. Countermeasures such as duration-normalising do not remove the effect. (iii)~A \emph{black-box}, commercially deployed detector exhibits behavior consistent with the same global ``short$\Rightarrow$fake'' prior: its false positives on real CommonVoice speech rise from \CVFprFour\ to \CVFprOne\ when audio is truncated from 4 to 1 seconds.
We thus argue that practitioners need to more carefully understand, clean, and in some cases even discard shortcut-affected datasets from training to prevent degraded model performance and malicious attacks on their models.
\end{abstract}

\section{Introduction}
\begin{figure}[t]\centering
\includegraphics[width=0.65\columnwidth]{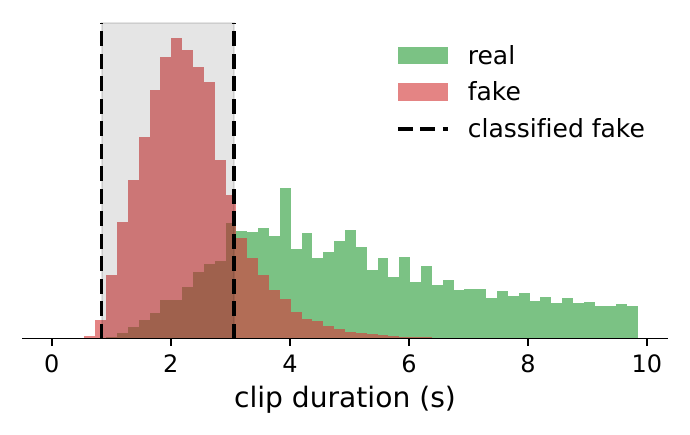}
\caption{A single-feature shortcut in the FakeOrReal dataset. The rule ``if a clip lasts between \BandDurFoRLo\ and \BandDurFoRHi\,s, label it fake, otherwise real'' (shaded band) alone classifies the corpus at \EerDurFoR\ EER; no listening is required.}
\label{fig:for}
\end{figure}

Audio deepfake detection, the task of separating real speech from fake speech, is deployed in security-critical settings: banks screen voice-authentication and call-centre audio, and consumer tools vet suspicious calls. The threat is concrete: documented deepfake fraud has caused \$2.19 billion in losses since 2019, \$1.65 billion in 2025 alone \citep{surfshark26}, including a bank heist in which a cloned director's voice authorised \$35 million in transfers \citep{forbes21}. Yet the corpora used to train and evaluate detectors carry \emph{shortcuts} (Figure~\ref{fig:for}): trivial, label-correlated features that have nothing to do with speech synthesis \citep{mccoy19,geirhos20}. Shortcuts are particularly harmful in this domain for three reasons. First, they are invisible to standard evaluation. Assume a dataset where most real clips are longer, and fake clips are shorter. A model that uses this information to predict the label will do well on a benchmark where the same length-label correlation holds. However, such a model has little incentive to learn  genuine fake evidence, and thus in-domain test metrics overstate capability \citep{kanervisto23}. Second, these features do not transfer: shortcut-reliant models degrade sharply out of distribution \citep{inthewild,spur-audio}, i.e. they work ``in the lab'' but not in real-world applications. Third, they are an attack surface: an adversary who pads, trims, re-gains or slows a clip manipulates exactly the features a shortcut-reliant detector relies on, evading detection without touching the synthesis artifacts \citep{mueller21}. Our production probe shows the consequence: shortening identical bona~fide audio raises its false-positive rate from \CVFprFour\ to \CVFprOne\ on consumer speech, consistent with a learned global ``short$\Rightarrow$fake'' prior.
Thus we show that:
\begin{itemize}
\item \textbf{Corpora are riddled with shortcuts.} In \FlaggedThirtyFive\ out of \NumCorpora\ corpora, a single shortcut feature (duration, silence, loudness, content) alone reaches $\le$35\% EER (as low as \EerLeadRawMLAAD).
\item \textbf{Detector predictions reflect the shortcut.} We train three state-of-the-art detectors (AASIST, TCM-ADD, Nes2Net) on FakeOrReal, a popular but shortcut-affected corpus.
Their predictions exhibit the behavior predicted by its duration shortcut: truncating real test speech drives false positives up (moderately in domain, but to \ASVDetFprOne\ out of domain), and standard duration-normalising preprocessing does not remove the effect.
\item \textbf{Commercial detectors are affected too.} A commercial, state-of-the-art system is impacted - for example, CommonVoice false positives rise \CVFprFour$\to$\CVFprOne\ at 1\,s.
\end{itemize}
\section{Related Work}
In audio deepfake detection and anti-spoofing, shortcut learning was first documented as a \emph{silence} artefact: on ASVspoof19~LA, the duration of leading silence alone classifies fakes at $\sim$85\% accuracy, and trimming silence degrades a trained countermeasure from 3.6\% to 15.5\% EER \citep{mueller21}; related observations date back to ASVspoof\,2017 \citep{chettri20} and trailing-silence effects \citep{lavrentyeva19}. Follow-up work showed the proportion of silence differs by class and that VAD-based removal degrades countermeasures \citep{zhang23silence}, and framed such artefacts within a general shortcut-construction methodology \citep{kanervisto23}; class-conditional bias beyond silence has been analysed through training dynamics \citep{beyond24}. Beyond acoustics, \citet{borzi22} report that encoding metadata such as bitrate helps separate real from synthetic voice, questioning what detectors actually learn; and \citet{smeu25} find silence- and loudness-based shortcuts in audio-\emph{visual} deepfake corpora (FakeAVCeleb, AV-Deepfake1M) and propose unsupervised training to circumvent them. Closest to our work, \citet{pascu25opensmile} show that single interpretable openSMILE features, such as mean unvoiced-segment length, separate individual ASVspoof\,5 attacks from real speech at as little as 0.8\% EER, and read anti-spoofing partly as recognition of TTS fingerprints. Concurrently, \citet{rubio26} use controlled acoustic interventions to expose shortcuts in spoofing countermeasures, finding non-speech (silence) intervals to be a dominant cue. \citet{stanek26} audit 39 deepfake-speech datasets, finding that omitted demographics and reused real-speech from shared audio sources artificially inflate the detector's generalization ability. While their audit covers dataset contents and documentation, we measure how easily trivial acoustic features separate real from fake audio, demonstrating that a deployed detector exploits the same shortcut.

Two gaps remain. First, prior analyses of audio datasets cover mostly silence as a shortcut; a systematic audit of trivially computable features (total clip duration, silence, loudness, speaker gender, spoken content) across 20 audio corpora in common use is, to our knowledge, absent. Second, evidence that a \emph{production} detector inherits these biases has been limited to silence-trimming ablations. In this paper, we provide a continuous truncation probe instead and show that a production model misclassifies short real speech as fake.
\section{Datasets}
We audit 20 corpora spanning the main lineages of audio deepfake detection data. \emph{Challenge benchmarks}: ASVspoof19~LA \citep{asvspoof2019}, ASVspoof21~LA/DF \citep{asvspoof2021}, ASVspoof~5 \citep{asvspoof5} and ADD2023 \citep{add2023}. \emph{Vocoder/TTS corpora}: WaveFake \citep{wavefake} paired with its real source LJSpeech \citep{ljspeech}, MLAAD \citep{mlaad} paired with M-AILABS \citep{mailabs} (English subset only, as their language distributions otherwise differ), LibriSeVoc \citep{librisevoc}, ODSS \citep{odss}, FakeOrReal \citep{fakeorreal}, DSD-Corpus \citep{dsdcorpus} and SONAR \citep{sonar}. \emph{In-the-wild and replayed audio}: In-The-Wild \citep{inthewild}, EchoFake \citep{echofake} and ReplayDF \citep{replaydf}. \emph{Voice cloning and scene manipulation}: ArcticEcho \citep{arcticecho} and SceneFake \citep{scenefake}. \emph{Non-English}: CFAD (Mandarin) \citep{cfad}, ArA-DF-2026 (Arabic) \citep{aradf2026} and HAV-DF (Hindi) \citep{havdf}. Corpora sizes and per-class statistics are given in supplementary Table~S1.

\begin{table}[t!]\centering\small
\setlength{\tabcolsep}{2.6pt}
\begin{tabular}{lcccc}
\toprule
Dataset & Duration & Silence & Loudness & Content \\
\midrule
ADD2023 & 40.8 & \textbf{17.5} & \textbf{27.6} & \textbf{23.5} \\
ArA-DF-2026 & 45.6 & \textbf{16.2} & \textbf{27.0} & 48.1 \\
ArcticEcho & 42.2 & \textbf{31.8} & 48.5 & 40.9 \\
ASVspoof19-LA & 39.6 & \textbf{22.9} & 48.2 & 39.5 \\
ASVspoof21-DF & 43.0 & \textbf{26.5} & 48.3 & \textbf{27.2} \\
ASVspoof21-LA & \textbf{33.5} & \textbf{19.9} & 44.4 & \textbf{32.3} \\
ASVspoof5 & 46.5 & 43.3 & 44.4 & 35.3 \\
CFAD & \textbf{29.7} & \textbf{31.0} & \textbf{33.5} & \textbf{30.3} \\
DSD-Corpus & 37.5 & \textbf{22.5} & 40.7 & \textbf{19.3} \\
EchoFake & 38.6 & \textbf{23.7} & 45.1 & 48.5 \\
FakeOrReal & \textbf{16.1} & \textbf{18.6} & \textbf{34.8} & \textbf{9.6} \\
HAV-DF & \textbf{27.0} & 37.8 & 45.6 & 36.6 \\
In-The-Wild & 41.7 & \textbf{29.3} & 36.5 & \textbf{21.7} \\
LibriSeVoc & 49.4 & 38.6 & 47.4 & 38.8 \\
MLAAD+M-AILABS & 46.5 & \textbf{2.9} & \textbf{31.8} & 46.4 \\
ODSS & 40.0 & 36.6 & 46.4 & 38.3 \\
ReplayDF & 46.1 & \textbf{24.8} & 49.3 & 46.4 \\
SceneFake & 49.0 & 49.1 & 48.7 & 47.1 \\
SONAR & \textbf{34.3} & \textbf{21.0} & \textbf{31.6} & \textbf{9.0} \\
WaveFake+LJSpeech & 44.6 & 45.0 & 37.4 & 43.7 \\
\midrule
\textit{Mean} & 39.6 & 28.0 & 40.9 & 34.1 \\
\bottomrule
\end{tabular}
\caption{Band-classifier EER (Eq.~\ref{eq:band}) per corpus and feature (50\% = unexploitable/a random distribution; $\le$35\% in bold; lower means the feature alone separates the classes better). The silence column reports, per corpus, the lowest EER among leading silence, trailing silence and silence ratio (i.e.\ the most exploitable silence variant); all three are in Table~\ref{tab:sil}. The content column is the cross-validated transcript classifier of the Methodology section, measured on up to 10k clips per class.}
\label{tab:eer}
\end{table}
\section{Methodology}
\paragraph{Corpora.} We audit 20 widely used corpora. Fake-only corpora are paired with their canonical real source as used in the literature (WaveFake+LJSpeech, MLAAD+M-AILABS). All measurements are made on the original, unprocessed audio as distributed, i.e., what the community downloads and trains on; labels follow each corpus's official protocol. Where trimmed audio is required (the silence-trimming experiment, the gender audit, the detector probes), we use 16\,kHz mono copies preprocessed with Silero~VAD~\citep{silerovad} trimming (0.1\,s margin), the standard silence mitigation \citep{mueller21}.

\paragraph{Three levels of detector.} We ask whether the same collection shortcut is reflected at three escalating levels of detector sophistication: (a)~a \emph{trivial} per-feature classifier (thresholding the scalar feature) measures whether the shortcut trivially predicts the label; (b)~\emph{white-box} academic detectors that we train ourselves on a shortcut-affected corpus, whose predictions exhibit the behavior predicted by the artifact; and (c)~a \emph{black-box}, commercially deployed detector, whose behavior is consistent with the artefact surviving into production. All three are probed with the same lever: truncating bona~fide audio cannot introduce synthesis artefacts, although it also reduces phonetic coverage and available evidence\rev{; for the white-box detectors we control for this, cf.~Table~\ref{tab:evidence}}.

\subsection{(a) Trivial per-feature classifier}
For our first experiment, we compute trivial acoustic features for every clip of every corpus (\NumPPClips\ files): 
\begin{itemize}
    \item duration of the audio file in seconds;
 \item leading, trailing and total silence via the WebRTC voice-activity detector (VAD)~\citep{webrtcvad} (30\,ms frames, aggressiveness 2, on a 16\,kHz mono resample); 
 \item integrated loudness at the native sample rate (LUFS, the broadcast-standard perceptual loudness unit, ITU-R BS.1770~\citep{bs1770});
 \item and finally, to measure whether the \emph{transcript} alone separates the classes, we transcribe up to 10{,}000 clips per class and corpus (\NumTranscribed\ clips total with Whisper large-v3-turbo~\citep{whisper}). Transcripts also include the speech rate (words per second) and we use it in a combined classifier.
\end{itemize}

\noindent For each corpus and scalar feature (duration, silence, loudness), we fit the simplest possible classifier: two thresholds $a < b$, one class inside, the other outside,
\begin{equation}
\hat{y}(x) \;=\;
\begin{cases}
\ell & \text{if } a \le x < b,\\
\bar{\ell} & \text{otherwise,}
\end{cases}
\label{eq:band}
\end{equation}
with $\ell,\bar{\ell} \in \{\text{fake},\text{real}\}$ in whichever assignment fits better. We try every pair of observed feature values (a single threshold is the special case $a{=}{-}\infty$) and report the equal-error rate (EER): the error at the operating point where false positives and false negatives are equally frequent, computed on the convex hull of the ROC operating points. An EER of 50\% means the feature is unexploitable; anything below 50\% means that the two-parameter rule can separate the real clips from the fake ones. The fitted band is drawn into every distribution plot; the grey shaded region marks where the rule outputs \emph{fake}. As an example, see Figure \ref{fig:for}.

For the content features, which are TF-IDF bag-of-word vectors, we train a logistic regression under 5-fold cross-validation (character $n$-grams for Mandarin).
The Content column of Table~\ref{tab:eer} reports the EER of the pooled
held-out scores, at the same balanced operating point as all
other numbers.

Note that these trivial classifiers are trained for diagnostic purposes, and are not production-ready detectors: their sole purpose is to expose how much information a single collection artefact carries, since any trained model of at least this capacity can exploit the same cue.

\paragraph{Raw vs.\ trimmed silence.} Because silence trimming alters the very feature under study, silence is measured under \emph{two} conditions: (i) on the original, unprocessed corpora, reported throughout the paper; and (ii) on the same corpora \emph{after} the Silero~VAD trim, measuring the residue that survives the standard mitigation (Table~\ref{tab:sil}). Residual silence is measured with a different detector (WebRTC-VAD) than the Silero~VAD that performs the trimming: the ruler is not the scissors, since measuring with the trimming VAD would by construction report no residue.

\subsection{(b) White-box academic detectors}
To test whether standard, fully-trained detector predictions reflect the aforementioned shortcuts, we train three widely-used architectures: AASIST~\citep{aasist}, TCM-ADD~\citep{tcmadd} and Nes2Net~\citep{nes2net} (wav2vec2 XLS-R~\citep{wav2vec2_xls_r} frontends, standard augmented recipes, early stopping on a held-out validation slice), on FakeOrReal alone, the corpus with the clearest duration shortcut, under a deterministic 80/20 re-split. At test time we truncate \emph{only the bona~fide} clips to their leading $\{1,\dots,4\}$\,s (fakes unchanged) and report, at each model's full-length EER threshold, the bona~fide false-positive rate; unchanged fake-class error rules out threshold recalibration. To ask whether the shortcut can be preprocessed away, we retrain and re-test each model under two duration-normalising regimes applied identically to train and test audio: \emph{loop}, where every clip is looped/cut to exactly 6\,s, and \emph{cut}, where every clip is truncated to at most 3\,s. We additionally probe the FakeOrReal-trained models out of domain on ASVspoof19-LA-eval (2{,}000 bona~fide + 2{,}000 spoof), where synthesis cues transfer poorly and the duration prior is expected to dominate.
\rev{To separate the shortcut from evidence loss, we also train each architecture on a duration-matched FakeOrReal subset (equal real and fake counts per 0.25\,s duration bin) and on a random subset of equal size, three seeds each.} 

\subsection{(c) Black-box commercial detector}
Finally we query an undisclosed, commercially deployed audio deepfake detection system of a major provider (architecture and provider withheld). The system is known to train on several of the audited, shortcut-affected corpora and is therefore a candidate for inheriting their biases. We score identical clips (up to 1000 per class, $\ge$4.5\,s, VAD-trimmed so that truncation removes speech rather than silence) truncated by keeping their leading $\{1,\dots,4\}$\,s. We report the \numDatasetsProbedCommercial\ probed corpora that are \emph{not} in the detector's training data, so the effect cannot be memorised training statistics; they span canonical benchmarks (ASVspoof21-DF, ASVspoof\,5), in-the-wild and consumer-microphone speech (In-The-Wild, CommonVoice) and replayed audio (EchoFake). As a separate check we also probe two in-training corpora whose fakes are the \emph{shorter} class (FakeOrReal, WaveFake+LJSpeech).
\section{Results}
\begin{figure*}[t]\centering
\includegraphics[width=\linewidth]{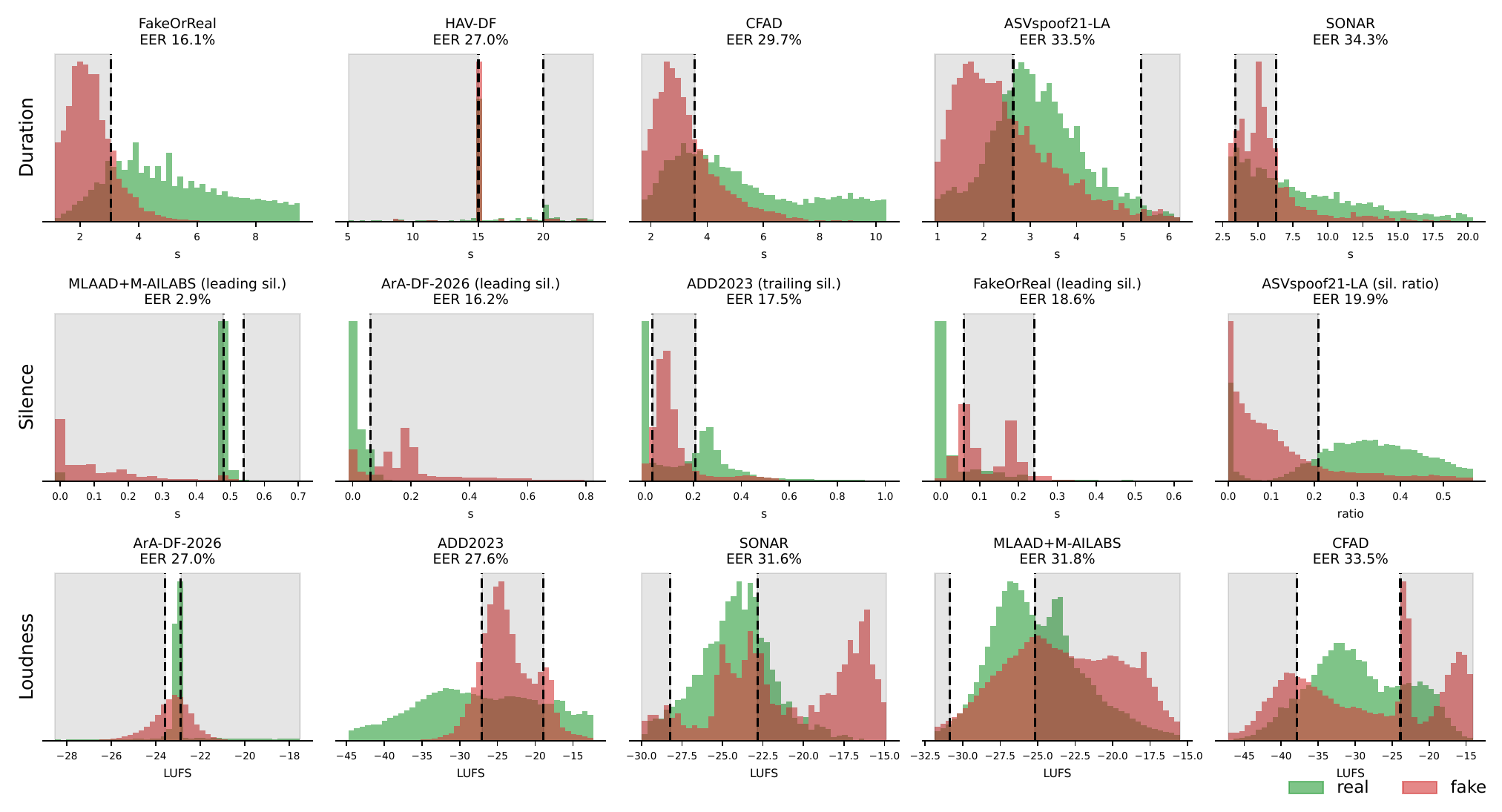}
\caption{The five most biased corpora per feature (rows: duration, silence, loudness; columns ordered by EER). Green: real, red: fake; dashed lines mark the fitted band thresholds and the grey region is where the rule outputs \emph{fake} (Eq.~\ref{eq:band}). All features are measured on the raw corpora; for silence, each panel shows the corpus's most biased variant (leading, trailing or ratio). Full 20-corpus grids for duration, silence and loudness are in the supplementary material (Figs.~S1--S3).}
\label{fig:worst}
\end{figure*}

\subsection{(a) Trivial per-feature classifier}
Table~\ref{tab:eer} shows for every corpus and feature the EER of the trivial per-feature classifier (Eq.~\ref{eq:band} for the scalars; and a TF-IDF-based logistic regression model for content); Figure~\ref{fig:worst} shows for each scalar feature the five most biased corpora's class-conditional distributions with the fitted band marked, making each shortcut visible as the split the band achieves (full 20-corpus grids in supplementary Figs.~S1--S3).
Silence is the strongest shortcut of all: leading non-speech alone classifies MLAAD+M-AILABS at \textbf{\EerLeadRawMLAAD} EER, the lowest single-feature EER in the audit, and leading, trailing and silence-ratio measures are clearly exploitable on several corpora (Table~\ref{tab:sil}). This reflects how each corpus was cut and assembled, not any synthesis artefact, and we show next that the community's standard fix, i.e. silence trimming, only partly removes it.
Duration is a strong and widespread shortcut: clip length alone classifies FakeOrReal at \textbf{\EerDurFoR} EER (fakes \DurFoRSpoof\,s vs.\ real \DurFoRBona\,s), HAV-DF at \EerDurHAVDF, CFAD at \EerDurCFAD, SONAR at \EerDurSONAR\ and ODSS at \EerDurODSS. Loudness reaches 27--38\% EER on eight corpora, e.g.\ ArA-DF-2026 at \EerLufsArA\ (its real clips are loudness-normalised to a narrow band at $-23$\,LUFS, its fakes are not), ADD2023 at \EerLufsADD, SONAR at \EerLufsSONAR\ and CFAD at \EerLufsCFAD.

\paragraph{Does silence trimming remove the silence shortcut?}
As a separate experiment, Table~\ref{tab:sil} compares silence EERs before and after Silero~VAD trimming. Untrimmed corpora carry heavy silence bias: leading silence alone classifies MLAAD+M-AILABS at \textbf{\EerLeadRawMLAAD} EER and ArA-DF-2026 at \EerLeadRawArA; trailing silence classifies SONAR at \EerTrailRawSONAR\ and EchoFake at \EerTrailRawEchoFake; the silence ratio classifies ASVspoof21~LA at \EerRatioRawASVxxi, DSD-Corpus at \EerRatioRawDSD\ and ASVspoof19~LA at \EerRatioRawASVI. Our leading-silence result on ASVspoof19~LA (\EerLeadRawASVI\ EER) independently replicates the artefact of \citet{mueller21} (85\% accuracy, i.e., $\sim$15\% error, with their VAD) under a different VAD and protocol. Trimming moves the mean silence-ratio EER from \MeanRatioRaw\ to \MeanRatioTrim\ and is thus a genuinely useful mitigation, but a class-conditional residue survives on several corpora (FakeOrReal leading \EerLeadTrimFoR\ post-trim, SONAR \EerTrailTrimSONAR, DSD-Corpus \EerRatioTrimDSD): fake and real clips differ in silence \emph{structure} (e.g., digital-zero vs.\ noise-floor boundaries, internal pauses), not merely in the amount a VAD can cut off.
ASVspoof\,5 and SceneFake are near-clean under both conditions. Notably, EchoFake acquires a trailing-silence artefact (\EerTrailRawEchoFake) through its replay re-recording pipeline.

\begin{table}[t]\centering\small
\setlength{\tabcolsep}{5pt}
\begin{tabular}{@{}p{2.9cm}rr|rr|rr@{}}
\toprule
 & \multicolumn{2}{c}{Leading sil.} & \multicolumn{2}{c}{Trailing sil.} & \multicolumn{2}{c}{Sil. ratio} \\
Dataset & raw & trim & raw & trim & raw & trim \\
\midrule
ADD2023 & 50.0 & 50.0 & \textbf{17.5} & \textbf{27.4} & \textbf{23.8} & \textbf{33.7} \\
ArA-DF-2026 & \textbf{16.2} & \textbf{27.2} & 36.1 & 35.9 & 46.8 & 42.1 \\
ArcticEcho & \textbf{31.8} & 35.8 & 38.0 & 39.6 & 46.6 & 45.6 \\
ASVspoof19-LA & \textbf{22.9} & 40.4 & 43.8 & 46.5 & \textbf{26.7} & 43.4 \\
ASVspoof21-DF & \textbf{32.2} & 47.2 & 43.2 & 47.3 & \textbf{26.5} & 46.2 \\
ASVspoof21-LA & \textbf{28.5} & 38.5 & 39.9 & 45.3 & \textbf{19.9} & 43.2 \\
ASVspoof5 & 46.0 & 46.0 & 48.7 & 49.2 & 43.3 & 43.0 \\
CFAD & \textbf{33.2} & 46.6 & \textbf{31.0} & 38.9 & 39.4 & 37.4 \\
DSD-Corpus & \textbf{29.8} & 40.7 & \textbf{34.6} & 39.3 & \textbf{22.5} & \textbf{33.1} \\
EchoFake & 40.8 & 44.2 & \textbf{23.7} & 37.9 & 39.5 & 43.4 \\
FakeOrReal & \textbf{18.6} & \textbf{24.4} & \textbf{24.2} & 35.9 & 38.3 & 41.0 \\
HAV-DF & 48.8 & 48.4 & 49.3 & 49.4 & 37.8 & 38.3 \\
In-The-Wild & \textbf{29.3} & 36.9 & 39.2 & 46.0 & 39.2 & 46.3 \\
LibriSeVoc & 38.6 & 38.7 & 47.5 & 47.5 & 47.2 & 47.1 \\
MLAAD+M-AILABS & \textbf{2.9} & 49.5 & \textbf{7.0} & 49.4 & \textbf{26.1} & 48.9 \\
ODSS & 41.4 & 47.1 & 36.6 & 49.2 & 43.2 & 46.5 \\
ReplayDF & \textbf{24.8} & 48.4 & \textbf{35.0} & 46.4 & 40.4 & 41.7 \\
SceneFake & 50.0 & 50.0 & 49.6 & 49.6 & 49.1 & 49.5 \\
SONAR & \textbf{30.0} & \textbf{31.7} & \textbf{21.0} & \textbf{27.8} & \textbf{24.3} & 43.4 \\
WaveFake+LJSpeech & 48.0 & 47.8 & 45.0 & 45.0 & 47.7 & 49.1 \\
\midrule
\textit{Mean} & 33.2 & 42.0 & 35.6 & 42.7 & 36.4 & 43.2 \\
\bottomrule
\end{tabular}
\caption{Silence EER per corpus, before (raw) and after (trim) Silero~VAD trimming, for three silence measures: leading silence, trailing silence, and the silence ratio (fraction of non-speech). Bold marks EER $\le$35\%, where that one silence measure alone carries substantial label information.}
\label{tab:sil}
\end{table}

\subsection{(b) White-box academic detectors}
We train AASIST, TCM-ADD and Nes2Net on FakeOrReal alone (deterministic 80/20 split; all three train to 93--94\% and reach 98.5--99.8\% in-domain test accuracy, see Table~\ref{tab:detprobe}). Truncating only the bona~fide test clips to 1\,s raises the in-domain false-positive rate of every model from 0.1--0.3\% to 4.2--4.8\% (at the full-length EER threshold), monotonically from 4\,s to 1\,s and with an unchanged fake-class error. In domain the effect is modest because genuine synthesis cues are available and dominate; out of domain it is decisive. On ASVspoof19-LA-eval the FakeOrReal-trained models drop to \ASVDetClean\ accuracy because those cues do not transfer, and truncating bona fides to 1\,s drives the false-positive rate from \ASVDetFprFull\ to \ASVDetFprOne\ (Table~\ref{tab:detprobe}).
For more complicated and unseen test data, this behavior is consistent with the models falling back on the duration prior and consequently flagging almost all short real speech as fake.

\paragraph{\rev{Shortcut or evidence loss?}}
\rev{Truncating a real clip to 1\,s removes speech evidence as well as length, so the rise in false positives can stem either from this loss of evidence or from the duration shortcut. To separate the two effects, we train detectors on three versions of the FakeOrReal training set and test all of them on the same clips, with the real test clips cut to 1\,s; the training audio itself is never truncated. (a)~\emph{Raw}: the full training set (53{,}418 clips), which contains the duration shortcut. (b)~\emph{Duration-matched}: a subset (17{,}248 clips) in which real and fake clips share the same duration distribution, which removes the shortcut. (c)~\emph{Size control}: a random subset of the same size as (b) that keeps the original duration imbalance, to check whether the smaller training set alone explains a difference. Since the test audio is identical, evidence loss is the same in all three experiments; only the shortcut differs.

Table~\ref{tab:evidence} shows the results. (a)~At a common 1\% clean-FPR threshold, raw-trained detectors flag 23.4\% of the 1\,s real clips as fake. (b)~Duration-matched detectors flag only 6.6\%; all nine duration-matched models (three architectures, three seeds each) lie below all nine raw-trained models. (c)~Size-control detectors flag 25.2\%, as many as raw-trained ones, so the smaller training set is not the cause. On untruncated out-of-domain speech, duration-matched and raw-trained detectors perform alike (29.5\% vs.\ 27.0\% FPR), so duration matching helps specifically on short input rather than making detectors more robust overall. Across operating points from 0.2\% to 5\% clean FPR, duration matching removes 56--72\% of the false positives at 1\,s (supplementary Table~S6). We therefore attribute most of the rise to the duration shortcut.}

\revp{Detectors trained on a second corpus, ASVspoof19-LA, whose duration shortcut is much weaker (duration-only EER 39.6\% vs.\ \EerDurFoR\ on FakeOrReal), fall in between: on the same 1\,s FakeOrReal clips they flag 14.4\% (24 models), with a strong dependence on architecture (Nes2Net 3.6\%, AASIST 20.5\%, TCM-ADD 19.1\%; supplementary Table~S8).}

\revo{The difference between raw-trained and duration-matched detectors is not an artefact of the hard cut: fading the cut over 20\,ms leaves every number unchanged, and taking the 1\,s window from the middle or end of the clip instead of the start preserves the difference (supplementary Table~S9).}

\paragraph{Duration bias cannot simply be preprocessed away.}
Normalising clip duration helps only partly (Table~\ref{tab:detprobe}, loop/cut). Looping every clip to 6\,s \emph{re-encodes} clip length as repetition periodicity and can \emph{amplify} the bias (AASIST 1\,s FPR rises to 29.7\%, TCM-ADD to 14.2\%), because a short clip looped to 6\,s is now visibly periodic. Cutting every clip to at most 3\,s reduces but does not remove it (1.0--3.3\% at 1\,s), because real clips now pile up at exactly 3\,s while fakes keep their natural, shorter lengths. Duration bias of this magnitude cannot be preprocessed away; such corpora need to be re-balanced or discarded. \revg{ Re-balancing, by contrast, removes most of the effect (Table~\ref{tab:evidence}).}

\begin{table}[t]\centering\small
\setlength{\tabcolsep}{2.2pt}
\begin{tabular}{@{}l rrr rr rrr@{}}
\toprule
& \multicolumn{5}{c}{FakeOrReal (in-domain)} & \multicolumn{3}{c}{ASV19-LA (OOD)} \\
\cmidrule(lr){2-6}\cmidrule(lr){7-9}
& \multicolumn{3}{c}{raw} & \multicolumn{1}{c}{loop} & \multicolumn{1}{c}{cut} & \multicolumn{3}{c}{raw} \\
\cmidrule(lr){2-4}\cmidrule(lr){5-5}\cmidrule(lr){6-6}\cmidrule(lr){7-9}
Model & Acc & FPR$_{\text{f}}$ & FPR$_{1}$ & FPR$_{1}$ & FPR$_{1}$ & Acc & FPR$_{\text{f}}$ & FPR$_{1}$ \\
\midrule
AASIST  & 99.6 & 0.1 & 4.8 & 29.7 & 1.0 & 67.3 & 23.8 & 100.0 \\
Nes2Net & 98.5 & 0.3 & 4.2 & 4.2  & 3.0 & 68.5 & 22.9 & 92.2 \\
TCM-ADD & 99.8 & 0.2 & 4.8 & 14.2 & 3.3 & 78.3 & 20.6 & 85.5 \\
\bottomrule
\end{tabular}
\caption{Three detectors trained on FakeOrReal only, probed in domain (FakeOrReal test split) and out of domain (ASVspoof19-LA-eval, 2{,}000 bona + 2{,}000 spoof). Acc: accuracy (\%) on unmodified, full-length test clips. FPR: false-positive rate (\%) on real clips, at each model's EER threshold on the unmodified set; the subscript gives the clip condition: $_{\text{f}}$ = full length, $_1$ = real clips truncated to their leading 1\,s. Fake clips are unchanged, ruling out threshold recalibration. \emph{loop} and \emph{cut} are FakeOrReal retrained under duration-normalising preprocessing (every clip looped to 6\,s, or cut to $\le$3\,s), applied identically to train and test. FPR$_1\!\gg\!$FPR$_{\text{f}}$ is consistent with duration-shortcut reliance, mild in domain but near-total out of domain.}
\label{tab:detprobe}
\end{table}

\begin{table}[t]\centering\small
\setlength{\tabcolsep}{3pt}
\begin{tabular}{@{}l r r r r r@{}}
\toprule
& & & \multicolumn{2}{c}{FoR test, real cut to 1\,s} & ASV19 \\
\cmidrule(lr){4-5}\cmidrule(l){6-6}
Training set & Clips & EER & FPR$_1$ & range & FPR$_{\text{f}}$ \\
\midrule
raw              & 53{,}418 & 0.12 & 23.4$\pm$4.4 & 17.5--29.4 & 27.0 \\
size control     & 17{,}248 & 0.16 & 25.2$\pm$9.9 & 12.6--41.3 & 21.0 \\
duration-matched & 17{,}248 & 0.56 & \textbf{6.6}$\pm$3.1 & 3.2--13.5 & 29.5 \\
\bottomrule
\end{tabular}
\caption{\rev{FakeOrReal training sets tested on identical audio; raw and size control keep the duration shortcut, duration-matched removes it. FPR (\%) at a threshold giving 1\% FPR on full-length real clips, for real test clips cut to 1\,s (FPR$_1$; mean$\pm$sd and range over 3 architectures $\times$ 3 seeds) and for untruncated ASVspoof19-LA real clips (FPR$_{\text{f}}$); EER: clean test EER (\%).}}
\label{tab:evidence}
\end{table}

\subsection{(c) Black-box commercial detector}
We measure how the detector's fake-score shifts as identical audio is truncated from 4\,s to 1\,s (keeping the leading segment; both classes are truncated the same way). We probe \numDatasetsProbedCommercial\ corpora, \emph{none of which are in the detector's training data}, so the shift cannot be attributed to memorised statistics of the probe corpora; supplementary Table~S2 lists per-corpus score drifts and per-length error rates. The headline is that \emph{real} speech is increasingly misclassified as fake as it shortens. On CommonVoice (crowdsourced, consumer-microphone real speech, the closest match to production traffic), the false-positive rate rises from \CVFprFour\ at 4\,s to \CVFprOne{} at 1\,s (mean score $\CVScoreFour\!\to\!\CVScoreOne$ on a 0--100 score scale); on EchoFake real clips from \EFFprFour\ to \EFFprOne.

Real scores move toward ``fake'' under truncation in \emph{all} \numDatasetsProbedCommercial\ held-out corpora with real speech (mean drift of $+8.7$ points). This behavior is consistent with a learned global ``short$\Rightarrow$fake'' prior.
Truncating fake speech serves as a control: indeed, it barely shifts prediction scores (mean drift of $-1.2$ points).

\section{Further Analysis}
\subsection{The Content Shortcut}
Non-parallel corpora draw their real and fake speech from different \emph{text} sources, so the label can be predictable from what is said before any acoustics are considered. Table~\ref{tab:eer} (Content column) confirms this at scale: the transcript classifies \ContentNumFlagged\ of 20 corpora at or below 35\% EER, with SONAR at \textbf{\EerContentSONAR}, FakeOrReal at \EerContentFoR, DSD-Corpus at \EerContentDSD, ASVspoof21~DF at \EerContentASVxxiDF\ and In-The-Wild at \EerContentITW. Table~\ref{tab:topics} shows the vocabulary that drives the two strongest cases. The mechanisms are legible directly from the words. In SONAR and DSD-Corpus, the fake side is LLM-generated prompt text (\emph{challenges, sky, voices, dreams; workshop, participants, community}), while the real side is narrative fiction. In FakeOrReal, real clips are formal read prose (Warren-report-style text: \emph{oswald, quote, president}) and fakes are conversational TTS test sentences (\emph{tom, want, please, yesterday}). In In-The-Wild, real clips of public figures discuss politics (\emph{people, democracy, china, nations, economy}) while fakes read literary and religious source material.

\begin{table*}[t]\centering\small
\setlength{\tabcolsep}{3.4pt}
\begin{tabular}{lc>{\raggedright\arraybackslash}p{3.2cm}>{\raggedright\arraybackslash}p{3.5cm}>{\raggedright\arraybackslash}p{3.2cm}>{\raggedright\arraybackslash}p{3.5cm}}
\toprule
 & & \multicolumn{2}{c}{Real} & \multicolumn{2}{c}{Fake} \\
\cmidrule(lr){3-4}\cmidrule(lr){5-6}
Dataset & EER & Vocabulary & Description & Vocabulary & Description \\
\midrule
SONAR & \textbf{9.0} & \textit{said, upon, little, first, see, one, great} & audiobook-style narrative fiction & \textit{challenges, sky, voices, wind, thank, rain, dreams} & LLM-generated prompt text: nature imagery, abstract nouns \\
FakeOrReal & \textbf{9.6} & \textit{oswald, quote, upon, philip, gregson, mrs, president} & formal read non-fiction (LJSpeech-style, incl.\ Warren-report passages) & \textit{tom, want, need, please, yesterday, stay, get} & conversational TTS test sentences: names, requests, small talk \\
\bottomrule
\end{tabular}
\caption{The two corpora with the lowest content EER: the most class-indicative words (logistic-regression coefficients over content words) and where each class's text comes from. Within each row, real and fake speech are drawn from visibly different text sources, so the classes are distinguishable by topic and register alone.}
\label{tab:topics}
\end{table*}

\paragraph{Style, topic, and the ASR channel.}
A transcript can leak the label through three channels, which we quantify separately (supplementary Table~S3): \emph{topic} (classifier restricted to content words), \emph{style} (classifier restricted to $\sim$180 function words, which carry no topic), and a residual \emph{ASR channel}: the speech recogniser mis-transcribes synthetic audio in systematic ways, so even corpora whose real and fake sides read the \emph{same} text are not fully at chance: on these three parallel-text corpora the classifier reaches \ContentControlLo--\ContentControlHi\ EER instead of 50\%. This is the strongest effect ASR errors alone can produce, and every content EER above is far lower, so topic and style, not transcription noise, drive those results. A direct check confirms the transcripts are trustworthy: against ground-truth text on the nine corpora that publish it, word error rate on real speech is \WerRealLo--\WerRealHi\ (supplementary Table~S5); it is higher on synthetic speech (e.g.\ \WerMlaadReal\ vs.\ \WerMlaadSpoof\ on MLAAD), but on the truly parallel WaveFake corpus the real/fake gap is only \WerWfReal--\WerWfSpoof, bounding the ASR channel where text is genuinely matched. We restrict MLAAD to its English clips throughout: its real and fake sides otherwise differ in \emph{language} (real: 8 languages; fake: over 50), which a bag-of-words classifier reads as a spurious content signal (all-language EER \EerContentMlaadAll\ vs.\ English-only \EerContentMLAAD). On SONAR the leak is topical (topic \EerTopicSONAR\ vs.\ style \EerStyleSONAR); on ASVspoof21~DF both channels are nearly as strong as the full transcript (topic \EerTopicASVxxiDF, style \EerStyleASVxxiDF), i.e., its fakes differ from its real clips in register as well as in what is said.

\subsection{Combining Trivial Features}
Finally, we combine all trivial features of this paper, namely: duration, leading/trailing silence, silence ratio, loudness, speech rate (i.e. the scalar-valued features) and the transcript score, in a logistic regression (nested cross-validation, so no feature or score is fit on evaluation data). In total, \ComboNumSingleDigit\ corpora fall to single-digit EER without any synthesis-related feature: SONAR at \textbf{\ComboSONAR}, FakeOrReal at \ComboFoR\ and DSD-Corpus at \ComboDSD, and MLAAD+M-AILABS at \ComboScalarsMLAAD.

This shows that the detector can perform exceptionally well (on held-out test data!), even though it has not learned anything about synthetic speech itself. Per-corpus results are in supplementary Table~S4.

\subsection{Speaker Gender: A Negative Result}
We also audited speaker gender, inferred with a public wav2vec2 gender classifier~\citep{gendermodel} applied to the Silero-trimmed 16\,kHz copies.
We validate against ground-truth speaker metadata and find the classifier to be reliable, achieving 97.3\% accuracy on DAPS (English) and 97.7\% on ArA-DF-2026 (Arabic). Measured as male/female \emph{composition}, i.e., on the classifier's rounded label, gender is not a shortcut in any of the 20 corpora: the largest class imbalance yields \GendBinWorst\ EER (\GendBinWorstDS: \GendBinWorstBonaMale\ male among real clips vs.\ \GendBinWorstSpoofMale\ among fakes), and every other corpus lies at \GendBinSecond\ or above.

The classifier's \emph{raw score}, however, does separate the classes on several corpora, most strongly LibriSeVoc at \GendScoreLSV\ EER, even though its composition is balanced (\LSVBonaMale\ vs.\ \LSVSpoofMale\ male; label EER \GendBinLSV). The signal lives in the saturated tails of the softmax: the fitted band declares ``real'' for scores that are confident but not extreme ($\LSVBandLo \le x < \LSVBandHi$), capturing \LSVBandBona\ of real but only \LSVBandSpoof\ of fake clips, because vocoded audio pushes the gender model to systematically \emph{more} extreme confidence than real recordings. 
Rounding to a label removes exactly this confidence information and with it all separability. Two conclusions follow: none of the audited corpora carries a gender-composition bias, and synthesis artefacts leak into the confidence of unrelated pretrained models, so a score-level split on a demographic attribute must not be mistaken for demographic bias.
\section{Mitigation}
Shortcuts are cheapest to prevent and increasingly expensive to remove. At
\emph{corpus construction} time, prevention is straightforward: draw real and
fake speech from the same text, speakers and recording chain where possible,
and apply any post-processing (loudness normalisation, trimming,
segmentation) to both classes identically or not at all (ArA-DF-2026
illustrates the failure mode: normalising only the real clips \emph{created}
its loudness shortcut, \EerLufsArA\ EER). Before release, an audit such as
ours takes minutes per corpus, and the per-feature EERs of
Table~\ref{tab:eer} belong on the dataset card, so users see what a
benchmark score can be achieved with.

For \emph{existing} corpora, our results caution against preprocessing as a
repair. Silence trimming, the standard mitigation, genuinely helps but
leaves an exploitable class-conditional residue (Table~\ref{tab:sil}), and
duration normalisation fares worse (Table~\ref{tab:detprobe}): looping every
clip to a fixed length re-encodes duration as repetition periodicity and can
\emph{amplify} the bias, while cutting merely compresses it. The principled
repair, resampling until the class-conditional feature distributions match,
is bounded by their overlap: on FakeOrReal the duration distributions
overlap by only \DurOverlapFoR, only \FoRRealInBand\ of real clips fall
inside the fake duration band at all, and \FoRFakeLong\ of fakes exceed
3.1\,s, so a duration-matched FakeOrReal discards two thirds of the corpus.
\revg{Yet the remaining third suffices: detectors trained on it keep a clean
EER of at most 1.3\% and flag 6.6\% instead of 23.4\% of 1\,s real clips
(Table~\ref{tab:evidence}). Re-balancing thus works where preprocessing fails,
at the cost of data; for corpora whose class distributions overlap even less,
it converges to discarding. 
}

What remains is to make shortcuts visible where they act. During training,
apply duration-, gain- and codec-augmentation label-independently so that no
trivial feature stays predictive. During evaluation, report the trivial
per-feature EER of Table~\ref{tab:eer} as a floor next to every benchmark
score, and complement in-domain metrics with manipulation probes such as our
truncation sweep, which surface a shortcut precisely because they change the
feature without changing the synthesis evidence.
\section{Conclusion}
The paper shifts the audio shortcut conversation from narrow silence analyses to a systematic, five-feature multi-corpus audit. 

The result is sobering: a 35\%-EER flag marks \FlaggedThirtyFive\ of \NumCorpora\ corpora on at least one feature, with extremes such as duration alone classifying FakeOrReal at \EerDurFoR\ EER and leading silence classifying MLAAD+M-AILABS at \EerLeadRawMLAAD, while speaker gender proves balanced in every corpus. The transcript alone classifies \ContentNumFlagged\ corpora at $\le$35\% EER, and combining the trivial features solves \ComboNumSingleDigit\ corpora at below $10\%$ EER. Silence trimming, the standard mitigation, helps (mean silence-ratio EER moves from \MeanRatioRaw\ to \MeanRatioTrim) but leaves exploitable residue, and replay pipelines reintroduce silence artefacts into otherwise clean corpora. These shortcuts are not merely measurable: three standard detectors (AASIST, TCM-ADD, Nes2Net) trained on FakeOrReal exhibit the behavior predicted by its duration shortcut, and truncating real test speech drives their false-positive rate to \ASVDetFprOne\ out of domain, where synthesis cues no longer mask the prior; looping or cutting clips to a fixed length does not remove the effect. A production detector likewise exhibits behavior consistent with a learned global ``short$\Rightarrow$fake'' prior: real scores drift toward ``fake'' as clips shorten on every probe corpus, and the practical cost lands on real speech (false positives on CommonVoice rise from \CVFprFour\ to \CVFprOne).

Dataset cards should report per-feature EERs, so users know what a benchmark score can be achieved with; detector builders should assume biased corpora remain in any large training mixture and apply length-, level- and silence-invariant preprocessing and sampling. Our per-corpus bias tables are included in the supplementary material, to make such audits routine.

\bibliography{refs}

@inproceedings{mueller21,
  author       = {Nicolas M. M{\"{u}}ller and
                  Franziska Dieckmann and
                  Pavel Czempin and
                  Roman Canals and
                  Konstantin B{\"{o}}ttinger and
                  Jennifer Williams},
  title        = {Speech is Silver, Silence is Golden: What do ASVspoof-trained Models
                  Really Learn?},
  booktitle    = {2021 Edition of the Automatic Speaker Verification and Spoofing
                  Countermeasures Challenge ({ASVspoof} 2021 Workshop)},
  pages        = {55--60},
  year         = {2021},
  doi          = {10.21437/ASVspoof.2021-9}
}

@article{zhang23silence,
  author       = {Yuxiang Zhang and
                  Zhuo Li and
                  Jingze Lu and
                  Hua Hua and
                  Wenchao Wang and
                  Pengyuan Zhang},
  title        = {The Impact of Silence on Speech Anti-Spoofing},
  journal      = {{IEEE} {ACM} Trans. Audio Speech Lang. Process.},
  volume       = {31},
  pages        = {3374--3389},
  year         = {2023},
  url          = {https://doi.org/10.1109/TASLP.2023.3306711},
  doi          = {10.1109/TASLP.2023.3306711}
}

@inproceedings{kanervisto23,
  author       = {Hye{-}jin Shim and
                  Rosa Gonz{\'{a}}lez Hautam{\"{a}}ki and
                  Md. Sahidullah and
                  Tomi Kinnunen},
  title        = {How to Construct Perfect and Worse-than-Coin-Flip Spoofing Countermeasures:
                  {A} Word of Warning on Shortcut Learning},
  booktitle    = {24th Annual Conference of the International Speech Communication Association,
                  Interspeech 2023, Dublin, Ireland, August 20-24, 2023},
  pages        = {785--789},
  publisher    = {{ISCA}},
  year         = {2023},
  url          = {https://doi.org/10.21437/Interspeech.2023-1901},
  doi          = {10.21437/INTERSPEECH.2023-1901}
}

@article{beyond24,
  author       = {Hye{-}jin Shim and
                  Md. Sahidullah and
                  Jee{-}weon Jung and
                  Shinji Watanabe and
                  Tomi Kinnunen},
  title        = {Beyond Silence: Bias Analysis through Loss and Asymmetric Approach
                  in Audio Anti-Spoofing},
  journal      = {CoRR},
  volume       = {abs/2406.17246},
  year         = {2024},
  url          = {https://doi.org/10.48550/arXiv.2406.17246},
  doi          = {10.48550/ARXIV.2406.17246},
  eprinttype   = {arXiv},
  eprint       = {2406.17246}
}

@article{chettri20,
  author       = {Bhusan Chettri and
                  Emmanouil Benetos and
                  Bob L. T. Sturm},
  title        = {Dataset Artefacts in Anti-Spoofing Systems: {A} Case Study on the
                  ASVspoof 2017 Benchmark},
  journal      = {{IEEE} {ACM} Trans. Audio Speech Lang. Process.},
  volume       = {28},
  pages        = {3018--3028},
  year         = {2020},
  url          = {https://doi.org/10.1109/TASLP.2020.3036777},
  doi          = {10.1109/TASLP.2020.3036777}
}

@inproceedings{lavrentyeva19,
  author       = {Galina Lavrentyeva and
                  Sergey Novoselov and
                  Andzhukaev Tseren and
                  Marina Volkova and
                  Artem Gorlanov and
                  Alexandr Kozlov},
  title        = {{STC} Antispoofing Systems for the ASVspoof2019 Challenge},
  booktitle    = {20th Annual Conference of the International Speech Communication Association,
                  Interspeech 2019, Graz, Austria, September 15-19, 2019},
  pages        = {1033--1037},
  publisher    = {{ISCA}},
  year         = {2019},
  url          = {https://doi.org/10.21437/Interspeech.2019-1768},
  doi          = {10.21437/INTERSPEECH.2019-1768}
}

@article{geirhos20,
  author       = {Robert Geirhos and
                  J{\"{o}}rn{-}Henrik Jacobsen and
                  Claudio Michaelis and
                  Richard S. Zemel and
                  Wieland Brendel and
                  Matthias Bethge and
                  Felix A. Wichmann},
  title        = {Shortcut learning in deep neural networks},
  journal      = {Nat. Mach. Intell.},
  volume       = {2},
  number       = {11},
  pages        = {665--673},
  year         = {2020},
  url          = {https://doi.org/10.1038/s42256-020-00257-z},
  doi          = {10.1038/S42256-020-00257-Z}
}

@misc{webrtcvad,
  author       = {John Wiseman},
  title        = {py-webrtcvad: Python interface to the {WebRTC} Voice Activity Detector},
  howpublished = {\url{https://github.com/wiseman/py-webrtcvad}},
  year         = {2016},
  note         = {GitHub repository}
}

@misc{silerovad,
  author       = {{Silero Team}},
  title        = {Silero {VAD}: pre-trained enterprise-grade Voice Activity Detector},
  howpublished = {\url{https://github.com/snakers4/silero-vad}},
  year         = {2020},
  note         = {GitHub repository}
}

@techreport{bs1770,
  author       = {{International Telecommunication Union}},
  title        = {Recommendation {ITU-R} {BS.1770-5}: Algorithms to measure audio programme
                  loudness and true-peak audio level},
  institution  = {International Telecommunication Union},
  number       = {ITU-R BS.1770-5},
  year         = {2023},
  url          = {https://www.itu.int/rec/R-REC-BS.1770/en}
}

@misc{gendermodel,
  author       = {Alef Iury Siqueira Ferreira},
  title        = {wav2vec2-large-xlsr-53-gender-recognition-librispeech},
  howpublished = {\url{https://huggingface.co/alefiury/wav2vec2-large-xlsr-53-gender-recognition-librispeech}},
  year         = {2023},
  note         = {Hugging Face model repository}
}

@article{asvspoof2019,
  author       = {Xin Wang and
                  Junichi Yamagishi and
                  Massimiliano Todisco and
                  H{\'e}ctor Delgado and
                  Andreas Nautsch and
                  Nicholas Evans and
                  Md Sahidullah and
                  Ville Vestman and
                  Tomi Kinnunen and
                  Kong Aik Lee and
                  Lauri Juvela and
                  Paavo Alku and
                  Yu-Huai Peng and
                  Hsin-Te Hwang and
                  Yu Tsao and
                  Hsin-Min Wang and
                  S{\'e}bastien Le Maguer and
                  Markus Becker and
                  Fergus Henderson and
                  Rob Clark and
                  Yu Zhang and
                  Quan Wang and
                  Ye Jia and
                  Kai Onuma and
                  Koji Mushika and
                  Takashi Kaneda and
                  Yuan Jiang and
                  Li-Juan Liu and
                  Yi-Chiao Wu and
                  Wen-Chin Huang and
                  Tomoki Toda and
                  Kou Tanaka and
                  Hirokazu Kameoka and
                  Ingmar Steiner and
                  Driss Matrouf and
                  Jean-Fran{\c c}ois Bonastre and
                  Avashna Govender and
                  Srikanth Ronanki and
                  Jing-Xuan Zhang and
                  Zhen-Hua Ling},
  title        = {ASVspoof 2019: {A} large-scale public database of synthesized, converted
                  and replayed speech},
  journal      = {Comput. Speech Lang.},
  volume       = {64},
  pages        = {101114},
  year         = {2020},
  url          = {https://doi.org/10.1016/j.csl.2020.101114},
  doi          = {10.1016/J.CSL.2020.101114}
}

@article{asvspoof2021,
  author       = {Xuechen Liu and Xin Wang and Md. Sahidullah and Jose Patino and
                  H{\'{e}}ctor Delgado and Tomi Kinnunen and Massimiliano Todisco and
                  Junichi Yamagishi and Nicholas W. D. Evans and Andreas Nautsch and
                  Kong Aik Lee},
  title        = {ASVspoof 2021: Towards Spoofed and Deepfake Speech Detection in the Wild},
  journal      = {{IEEE} {ACM} Trans. Audio Speech Lang. Process.},
  volume       = {31},
  pages        = {2507--2522},
  year         = {2023},
  url          = {https://doi.org/10.1109/TASLP.2023.3285283},
  doi          = {10.1109/TASLP.2023.3285283}
}

@article{asvspoof5,
  author       = {Xin Wang and H{\'{e}}ctor Delgado and Hemlata Tak and Jee{-}weon Jung and
                  Hye{-}jin Shim and Massimiliano Todisco and Ivan Kukanov and Xuechen Liu and
                  Md. Sahidullah and Tomi Kinnunen and Nicholas W. D. Evans and Kong Aik Lee and
                  Junichi Yamagishi and Myeonghun Jeong and Ge Zhu and Yongyi Zang and
                  You Zhang and Soumi Maiti and Florian Lux and Nicolas M{\"{u}}ller and
                  Wangyou Zhang and Chengzhe Sun and Shuwei Hou and Siwei Lyu and
                  S{\'{e}}bastien Le Maguer and Cheng Gong and Hanjie Guo and Liping Chen and
                  Vishwanath Pratap Singh},
  title        = {ASVspoof 5: Design, collection and validation of resources for spoofing,
                  deepfake, and adversarial attack detection using crowdsourced speech},
  journal      = {Comput. Speech Lang.},
  volume       = {95},
  pages        = {101825},
  year         = {2026},
  url          = {https://doi.org/10.1016/j.csl.2025.101825},
  doi          = {10.1016/J.CSL.2025.101825}
}

@inproceedings{add2023,
  author       = {Jiangyan Yi and Jianhua Tao and Ruibo Fu and Xinrui Yan and
                  Chenglong Wang and Tao Wang and Chu Yuan Zhang and Xiaohui Zhang and
                  Yan Zhao and Yong Ren and Le Xu and Junzuo Zhou and Hao Gu and
                  Zhengqi Wen and Shan Liang and Zheng Lian and Shuai Nie and Haizhou Li},
  title        = {{ADD} 2023: the Second Audio Deepfake Detection Challenge},
  booktitle    = {Proceedings of the Workshop on Deepfake Audio Detection and Analysis
                  co-located with 32th International Joint Conference on Artificial
                  Intelligence {(IJCAI} 2023), Macao, China, August 19, 2023},
  series       = {{CEUR} Workshop Proceedings},
  volume       = {3597},
  pages        = {125--130},
  publisher    = {CEUR-WS.org},
  year         = {2023},
  url          = {https://ceur-ws.org/Vol-3597/paper21.pdf}
}

@inproceedings{fakeorreal,
  author       = {Ricardo Reimao and Vassilios Tzerpos},
  title        = {FoR: {A} Dataset for Synthetic Speech Detection},
  booktitle    = {2019 International Conference on Speech Technology and Human-Computer
                  Dialogue, SpeD 2019, Timisoara, Romania, October 10-12, 2019},
  pages        = {1--10},
  publisher    = {{IEEE}},
  year         = {2019},
  url          = {https://doi.org/10.1109/SPED.2019.8906599},
  doi          = {10.1109/SPED.2019.8906599}
}

@inproceedings{inthewild,
  author       = {Nicolas M. M{\"{u}}ller and Pavel Czempin and Franziska Dieckmann and
                  Adam Froghyar and Konstantin B{\"{o}}ttinger},
  title        = {Does Audio Deepfake Detection Generalize?},
  booktitle    = {23rd Annual Conference of the International Speech Communication Association,
                  Interspeech 2022, Incheon, Korea, September 18-22, 2022},
  pages        = {2783--2787},
  publisher    = {{ISCA}},
  year         = {2022},
  url          = {https://doi.org/10.21437/Interspeech.2022-108},
  doi          = {10.21437/INTERSPEECH.2022-108}
}

@inproceedings{wavefake,
  author       = {Joel Frank and Lea Sch{\"{o}}nherr},
  title        = {WaveFake: {A} Data Set to Facilitate Audio Deepfake Detection},
  booktitle    = {Proceedings of the Neural Information Processing Systems Track on
                  Datasets and Benchmarks 1, NeurIPS Datasets and Benchmarks 2021},
  year         = {2021},
  url          = {https://datasets-benchmarks-proceedings.neurips.cc/paper/2021/hash/c74d97b01eae257e44aa9d5bade97baf-Abstract-round2.html}
}

@misc{ljspeech,
  author       = {Keith Ito and Linda Johnson},
  title        = {The LJ Speech Dataset},
  howpublished = {\url{https://keithito.com/LJ-Speech-Dataset/}},
  year         = {2017}
}

@misc{mailabs,
  author       = {Imdat Solak},
  title        = {The M-AILABS Speech Dataset},
  howpublished = {\url{https://web.archive.org/web/20240421010552/https://www.caito.de/2019/01/03/the-m-ailabs-speech-dataset/}},
  year         = {2019},
  note         = {Originally published at caito.de; archived copy verified}
}

@inproceedings{mlaad,
  author       = {Nicolas M. M{\"{u}}ller and Piotr Kawa and Wei Herng Choong and
                  Edresson Casanova and Eren G{\"{o}}lge and Thorsten M{\"{u}}ller and
                  Piotr Syga and Philip Sperl and Konstantin B{\"{o}}ttinger},
  title        = {{MLAAD:} The Multi-Language Audio Anti-Spoofing Dataset},
  booktitle    = {International Joint Conference on Neural Networks, {IJCNN} 2024, Yokohama,
                  Japan, June 30 - July 5, 2024},
  pages        = {1--7},
  publisher    = {{IEEE}},
  year         = {2024},
  url          = {https://doi.org/10.1109/IJCNN60899.2024.10650962},
  doi          = {10.1109/IJCNN60899.2024.10650962}
}

@inproceedings{librisevoc,
  author       = {Chengzhe Sun and Shan Jia and Shuwei Hou and Siwei Lyu},
  title        = {AI-Synthesized Voice Detection Using Neural Vocoder Artifacts},
  booktitle    = {{IEEE/CVF} Conference on Computer Vision and Pattern Recognition,
                  {CVPR} 2023 - Workshops, Vancouver, BC, Canada, June 17-24, 2023},
  pages        = {904--912},
  publisher    = {{IEEE}},
  year         = {2023},
  url          = {https://doi.org/10.1109/CVPRW59228.2023.00097},
  doi          = {10.1109/CVPRW59228.2023.00097}
}

@article{scenefake,
  author       = {Jiangyan Yi and Chenglong Wang and Jianhua Tao and Chu Yuan Zhang and
                  Cunhang Fan and Zhengkun Tian and Haoxin Ma and Ruibo Fu},
  title        = {SceneFake: An initial dataset and benchmarks for scene fake audio detection},
  journal      = {Pattern Recognit.},
  volume       = {152},
  pages        = {110468},
  year         = {2024},
  url          = {https://doi.org/10.1016/j.patcog.2024.110468},
  doi          = {10.1016/J.PATCOG.2024.110468}
}

@article{cfad,
  author       = {Haoxin Ma and Jiangyan Yi and Chenglong Wang and Xinrui Yan and
                  Jianhua Tao and Tao Wang and Shiming Wang and Ruibo Fu},
  title        = {{CFAD:} {A} Chinese dataset for fake audio detection},
  journal      = {Speech Commun.},
  volume       = {164},
  pages        = {103122},
  year         = {2024},
  url          = {https://doi.org/10.1016/j.specom.2024.103122},
  doi          = {10.1016/J.SPECOM.2024.103122}
}

@inproceedings{dsdcorpus,
  author       = {Thien{-}Phuc Doan and Hung Dinh{-}Xuan and Taewon Ryu and Inho Kim and
                  Woongjae Lee and Kihun Hong and Souhwan Jung},
  title        = {Trident of Poseidon: {A} Generalized Approach for Detecting Deepfake Voices},
  booktitle    = {Proceedings of the 2024 on {ACM} {SIGSAC} Conference on Computer and
                  Communications Security, {CCS} 2024, Salt Lake City, UT, USA, October 14-18, 2024},
  pages        = {2222--2235},
  publisher    = {{ACM}},
  year         = {2024},
  url          = {https://doi.org/10.1145/3658644.3690311},
  doi          = {10.1145/3658644.3690311}
}

@inproceedings{odss,
  author       = {Artem Yaroshchuk and Christoforos Papastergiopoulos and Luca Cuccovillo and
                  Patrick Aichroth and Konstantinos Votis and Dimitrios Tzovaras},
  title        = {An Open Dataset of Synthetic Speech},
  booktitle    = {{IEEE} International Workshop on Information Forensics and Security,
                  {WIFS} 2023, N{\"{u}}rnberg, Germany, December 4-7, 2023},
  pages        = {1--6},
  publisher    = {{IEEE}},
  year         = {2023},
  url          = {https://doi.org/10.1109/WIFS58808.2023.10374863},
  doi          = {10.1109/WIFS58808.2023.10374863}
}

@article{sonar,
  author       = {Xiang Li and Pin{-}Yu Chen and Wenqi Wei},
  title        = {Where are We in Audio Deepfake Detection? {A} Systematic Analysis over Generative and Detection Models},
  journal      = {{ACM} Transactions on Internet Technology},
  volume       = {25},
  number       = {3},
  pages        = {1--19},
  year         = {2025},
  doi          = {10.1145/3736765}
}

@inproceedings{arcticecho,
  author       = {Soham Gangopadhyay and Inderpreet Singh and Prateek Pandya and
                  Ashish Mani and Sumit Goswami},
  title        = {ArcticEcho: {A} Novel Speaker-Controlled Voice Cloning Dataset for
                  Modern Deepfake Detection Benchmarking},
  booktitle    = {Asia Pacific Signal and Information Processing Association Annual
                  Summit and Conference, {APSIPA} {ASC} 2025, Singapore, October 22-24, 2025},
  pages        = {2235--2240},
  publisher    = {{IEEE}},
  year         = {2025},
  url          = {https://doi.org/10.1109/APSIPAASC65261.2025.11249340},
  doi          = {10.1109/APSIPAASC65261.2025.11249340}
}

@article{echofake,
  author       = {Tong Zhang and Yihuan Huang and Yanzhen Ren},
  title        = {EchoFake: {A} Replay-Aware Dataset for Practical Speech Deepfake Detection},
  journal      = {CoRR},
  volume       = {abs/2510.19414},
  year         = {2025},
  url          = {https://doi.org/10.48550/arXiv.2510.19414},
  doi          = {10.48550/ARXIV.2510.19414},
  eprinttype   = {arXiv},
  eprint       = {2510.19414}
}

@inproceedings{replaydf,
  author       = {Nicolas M. M{\"{u}}ller and Piotr Kawa and Wei Herng Choong and
                  Adriana Stan and Aditya Tirumala Bukkapatnam and Karla Pizzi and
                  Alexander Wagner and Philip Sperl},
  title        = {Replay Attacks Against Audio Deepfake Detection},
  booktitle    = {26th Annual Conference of the International Speech Communication Association,
                  Interspeech 2025, Rotterdam, The Netherlands, 17-21 August 2025},
  pages        = {2245--2249},
  publisher    = {{ISCA}},
  year         = {2025},
  url          = {https://doi.org/10.21437/Interspeech.2025-20},
  doi          = {10.21437/INTERSPEECH.2025-20}
}

@misc{aradf2026,
  author       = {{ArabicSpeech}},
  title        = {ArA-DF-2026: Arabic Speech Deepfake Detection Dataset},
  year         = {2026},
  howpublished = {Hugging Face dataset},
  url          = {https://huggingface.co/datasets/ArabicSpeech/ArA-DF-2026},
  note         = {Arabic audio deepfake detection challenge dataset; accessed 2026-07-02}
}

@article{havdf,
  author       = {Sukhandeep Kaur and Mubashir Buhari and Naman Khandelwal and
                  Priyansh Tyagi and Kiran Sharma},
  title        = {Hindi audio-video-Deepfake {(HAV-DF):} {A} Hindi language-based Audio-video
                  Deepfake Dataset},
  journal      = {CoRR},
  volume       = {abs/2411.15457},
  year         = {2024},
  url          = {https://doi.org/10.48550/arXiv.2411.15457},
  doi          = {10.48550/ARXIV.2411.15457},
  eprinttype   = {arXiv},
  eprint       = {2411.15457}
}

@inproceedings{pascu25opensmile,
  author       = {Octavian Pascu and Dan Oneata and Horia Cucu and Nicolas M. M{\"{u}}ller},
  title        = {Easy, Interpretable, Effective: openSMILE for voice deepfake detection},
  booktitle    = {2025 {IEEE} International Conference on Acoustics, Speech and Signal
                  Processing, {ICASSP} 2025, Hyderabad, India, April 6-11, 2025},
  pages        = {1--5},
  publisher    = {{IEEE}},
  year         = {2025},
  url          = {https://doi.org/10.1109/ICASSP49660.2025.10890543},
  doi          = {10.1109/ICASSP49660.2025.10890543}
}

@inproceedings{smeu25,
  author       = {Stefan Smeu and Dragos{-}Alexandru Boldisor and Dan Oneata and Elisabeta Oneata},
  title        = {Circumventing Shortcuts in Audio-visual Deepfake Detection Datasets
                  with Unsupervised Learning},
  booktitle    = {{IEEE/CVF} Conference on Computer Vision and Pattern Recognition,
                  {CVPR} 2025, Nashville, TN, USA, June 11-15, 2025},
  pages        = {18815--18825},
  publisher    = {Computer Vision Foundation / {IEEE}},
  year         = {2025},
  doi          = {10.1109/CVPR52734.2025.01753}
}

@inproceedings{borzi22,
  author       = {Stefano Borz{\`{\i}} and Oliver Giudice and Filippo Stanco and Dario Allegra},
  title        = {Is synthetic voice detection research going into the right direction?},
  booktitle    = {{IEEE/CVF} Conference on Computer Vision and Pattern Recognition Workshops,
                  {CVPR} Workshops 2022, New Orleans, LA, USA, June 19-20, 2022},
  pages        = {71--80},
  publisher    = {{IEEE}},
  year         = {2022},
  doi          = {10.1109/CVPRW56347.2022.00017}
}

@inproceedings{whisper,
  author       = {Alec Radford and Jong Wook Kim and Tao Xu and Greg Brockman and
                  Christine McLeavey and Ilya Sutskever},
  title        = {Robust Speech Recognition via Large-Scale Weak Supervision},
  booktitle    = {International Conference on Machine Learning, {ICML} 2023, 23-29 July
                  2023, Honolulu, Hawaii, {USA}},
  series       = {Proceedings of Machine Learning Research},
  volume       = {202},
  pages        = {28492--28518},
  publisher    = {{PMLR}},
  year         = {2023},
}

@inproceedings{mccoy19,
  author       = {R. Thomas McCoy and Ellie Pavlick and Tal Linzen},
  title        = {Right for the Wrong Reasons: Diagnosing Syntactic Heuristics in Natural
                  Language Inference},
  booktitle    = {Proceedings of the 57th Annual Meeting of the Association for Computational
                  Linguistics, {ACL} 2019, Florence, Italy, July 28 - August 2, 2019,
                  Volume 1: Long Papers},
  pages        = {3428--3448},
  publisher    = {Association for Computational Linguistics},
  year         = {2019},
}

@misc{forbes21,
  author       = {Thomas Brewster},
  title        = {Fraudsters Cloned Company Director's Voice In \$35 Million Heist, Police Find},
  howpublished = {Forbes, October 14. \url{https://www.forbes.com/sites/thomasbrewster/2021/10/14/huge-bank-fraud-uses-deep-fake-voice-tech-to-steal-millions/}},
  year         = {2021}
}

@misc{surfshark26,
  author       = {{Surfshark Research}},
  title        = {Global Deepfake Fraud Reaches \$2.19B --- {US} Leads in Losses},
  howpublished = {\url{https://surfshark.com/research/chart/deepfake-fraud-countries}},
  year         = {2026}
}

@article{spur-audio,
  title={SpurAudio: A Benchmark for Studying Shortcut Learning in Few-Shot Audio Classification},
  author={Ayoub, Giries Abu and Tukan, Morad and Mualem, Loay},
  journal={arXiv preprint arXiv:2605.13672},
  year={2026}
}

@misc{rubio26,
  author       = {Santiago Rubio and Pilar Bello and Dayana Ribas and Antonio Miguel and
                  Eduardo Lleida and Alfonso Ortega},
  title        = {An Intervention-Based Framework for Shortcut Diagnosis in Spoofing
                  Countermeasures},
  howpublished = {Odyssey 2026: The Speaker and Language Recognition Workshop; arXiv:2607.03150},
  year         = {2026}
}

@misc{stanek26,
  author       = {Vojt{\v{e}}ch Stan{\v{e}}k and Eva Trnovsk{\'a} and Kamil Malinka and Anton Firc},
  title        = {Ethical and Technical Limits of Deepfake Speech Datasets},
  howpublished = {Interspeech 2026; arXiv:2606.10911},
  year         = {2026}
}

@inproceedings{aasist,
  title={{AASIST}: Audio anti-spoofing using integrated spectro-temporal graph attention networks},
  author={Jung, Jee-weon and Heo, Hee-Soo and Tak, Hemlata and Shim, Hye-jin and Chung, Joon Son and Lee, Bong-Jin and Yu, Ha-Jin and Evans, Nicholas},
  booktitle={IEEE International Conference on Acoustics, Speech and Signal Processing (ICASSP)},
  pages={6367--6371},
  year={2022}
}

@inproceedings{tcmadd,
  title={Temporal-channel modeling in multi-head self-attention for synthetic speech detection},
  author={Truong, Duc-Tuan and Tao, Ruijie and Nguyen, Tuan and Luong, Hieu-Thi and Lee, Kong Aik and Chng, Eng Siong},
  booktitle={Interspeech},
  pages={537--541},
  year={2024}
}

@article{nes2net,
  title={{Nes2Net}: A lightweight nested architecture for foundation model driven speech anti-spoofing},
  author={Liu, Tianchi and Truong, Duc-Tuan and Das, Rohan Kumar and Lee, Kong Aik and Li, Haizhou},
  journal={arXiv preprint arXiv:2504.05657},
  year={2025}
}

@inproceedings{wav2vec2_xls_r,
  title     = {{XLS-R: Self-supervised Cross-lingual Speech Representation Learning at Scale}},
  author    = {Arun Babu and Changhan Wang and Andros Tjandra and Kushal Lakhotia and Qiantong Xu and Naman Goyal and Kritika Singh and Patrick {von Platen} and Yatharth Saraf and Juan Pino and Alexei Baevski and Alexis Conneau and Michael Auli},
  year      = {2022},
  booktitle = {{Interspeech 2022}},
  pages     = {2278--2282},
  doi       = {10.21437/Interspeech.2022-143},
  issn      = {2958-1796},
}

\appendix
\setcounter{figure}{0}\setcounter{table}{0}
\renewcommand{\thefigure}{S\arabic{figure}}
\renewcommand{\thetable}{S\arabic{table}}

\section{Appendix}

\section{Additional distributions and statistics}
\begin{figure*}[t]\centering
\includegraphics[width=\linewidth]{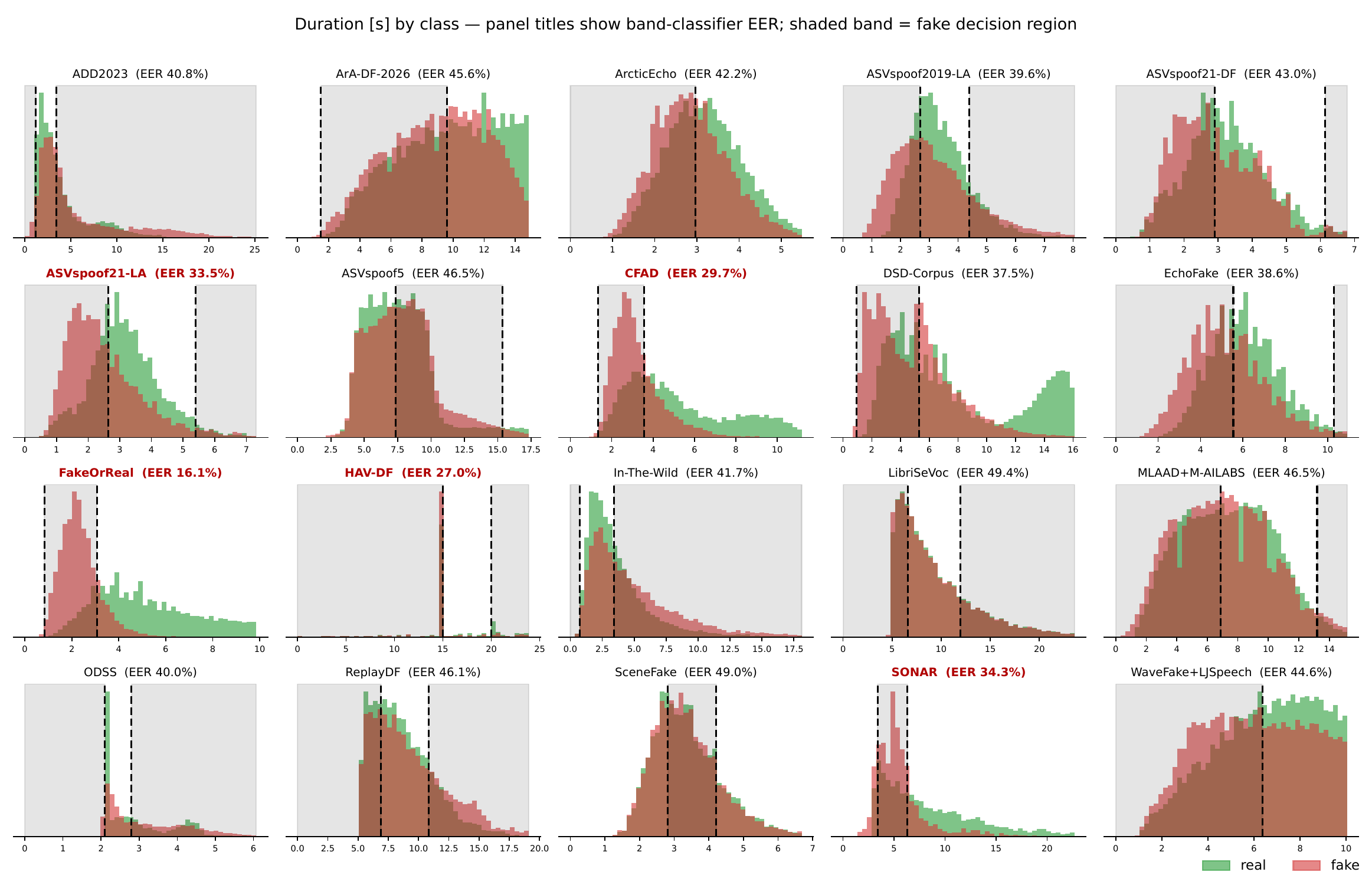}
\caption{Clip-duration distributions by class (green: real, red: fake). Dashed lines mark the fitted band thresholds and the grey region is where the rule outputs fake; panel titles give the resulting EER (bold red: EER $\le$ 35\%, matching the tables). Note that EER reflects bulk overlap: e.g., DSD-Corpus shows a visually striking real tail ($>$10\,s: \DSDTailBona\ vs.\ \DSDTailSpoof) yet its quartiles below the median coincide across classes, so even the optimal band leaves EER \EerDurDSD.}
\label{fig:appdur}
\end{figure*}

\begin{figure*}[t]\centering
\includegraphics[width=\linewidth]{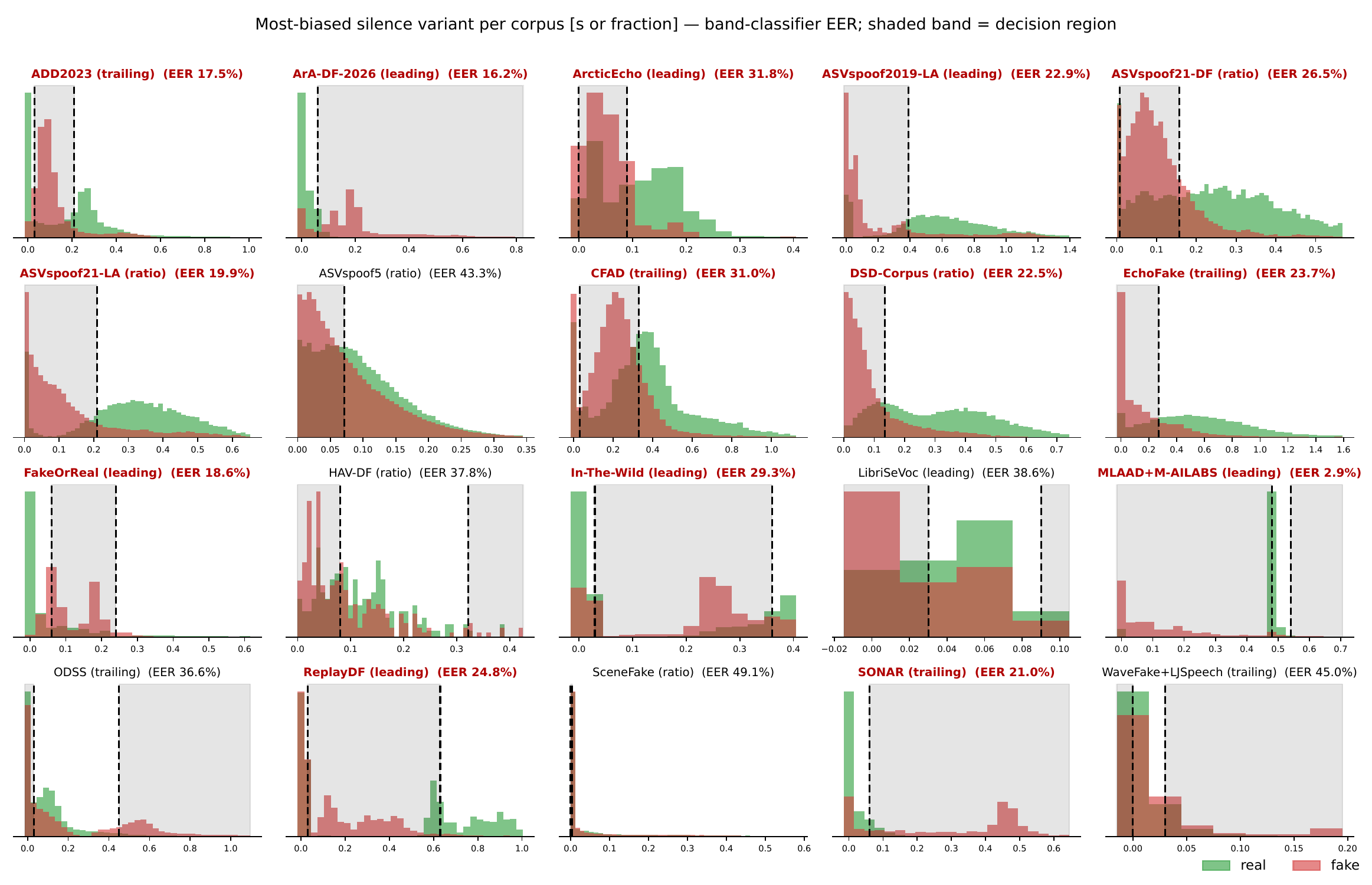}
\caption{Silence distributions by class; each panel shows the corpus's most biased variant (leading, trailing or ratio, as in Table~1), with fitted decision bands (bold red: EER $\le$ 35\%). Per-variant EERs for all corpora are in the main-paper silence table.}\label{fig:sil}
\end{figure*}

\begin{figure*}[t]\centering
\includegraphics[width=\linewidth]{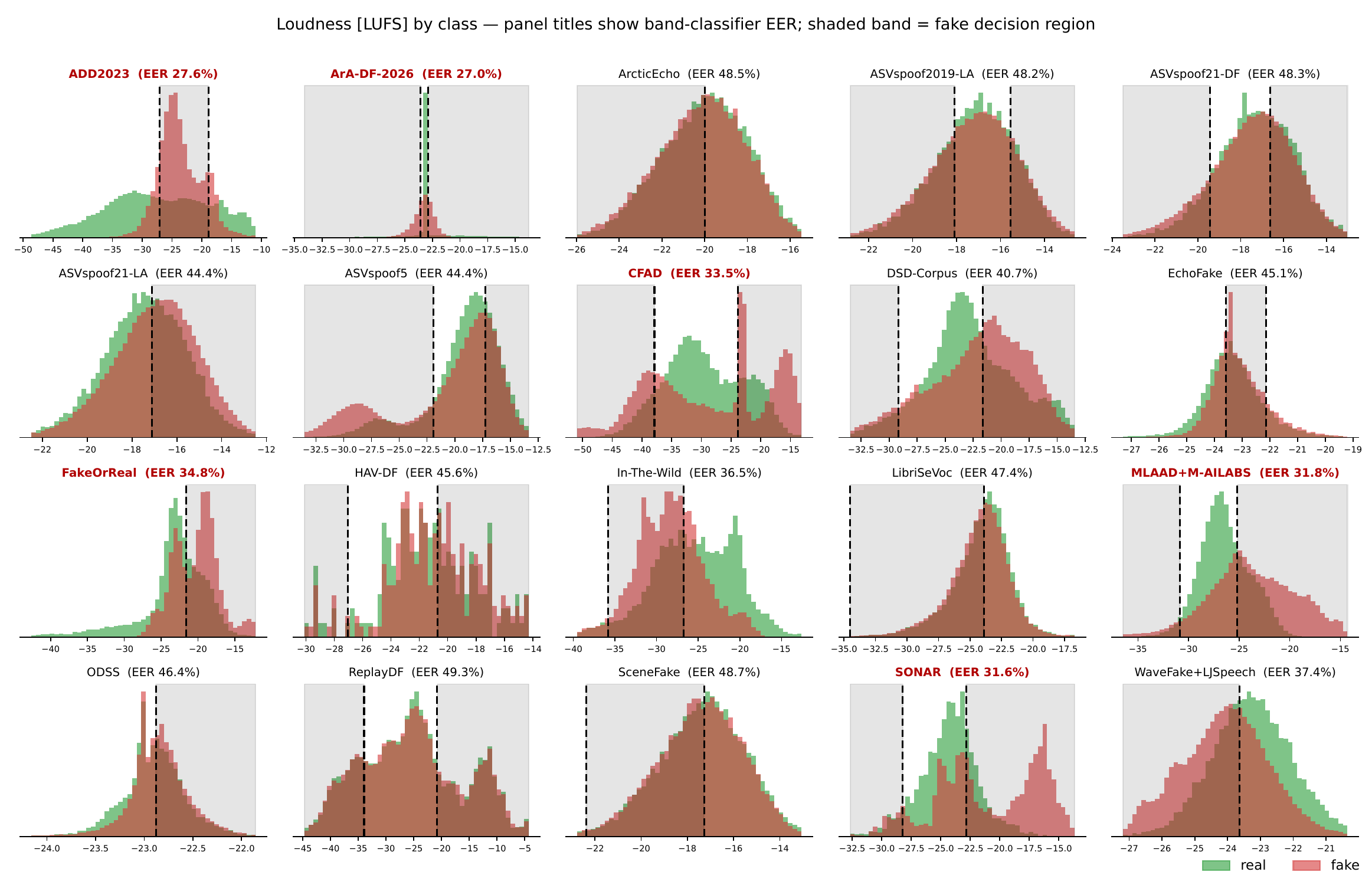}
\caption{Integrated loudness (LUFS) distributions by class, with fitted decision bands (bold red: EER $\le$ 35\%).}\label{fig:lufs}
\end{figure*}

This supplement provides the full 20-corpus
distribution grids for duration, silence and loudness (Figs.~\ref{fig:appdur}--\ref{fig:lufs}), per-class
feature statistics (Table~\ref{tab:meanstd}), the unabridged truncation-probe results
(Table~\ref{tab:truncfull}), the transcript-based EERs with the style/topic decomposition
(Table~\ref{tab:contentmatrix}), the combined trivial-feature classifier (Table~\ref{tab:combo}), and Whisper transcription quality against ground truth (Table~\ref{tab:wer})\rev{, as well as the operating-point sweep (Table~\ref{tab:sweep}) and per-run results (Table~\ref{tab:evidencerun}) for the shortcut-vs.-evidence experiment}\revp{, and detectors trained on ASVspoof19-LA (Table~\ref{tab:asv19train})}\revo{, and cut-edge and window-position controls (Table~\ref{tab:cutctrl})}.

\begin{table*}[t]\centering\small
\setlength{\tabcolsep}{2.5pt}
\begin{tabular}{lcccccc}
\toprule
 & \multicolumn{2}{c}{Duration} & \multicolumn{2}{c}{Silence (raw)} & \multicolumn{2}{c}{Loudness} \\
Dataset & real & fake & real & fake & real & fake \\
\midrule
ADD2023 & 4.21$\pm$4.37 & 6.97$\pm$9.39 & \cellcolor{effL}0.22$\pm$0.15 & \cellcolor{effL}0.09$\pm$0.07 & \cellcolor{effM}-27.4$\pm$8.8 & \cellcolor{effM}-23.5$\pm$3.7 \\
ArA-DF-2026 & 9.78$\pm$3.26 & 9.06$\pm$3.19 & 0.09$\pm$0.07 & 0.09$\pm$0.07 & -23.0$\pm$3.5 & -23.4$\pm$1.2 \\
ArcticEcho & 3.21$\pm$0.92 & 2.89$\pm$0.90 & 0.08$\pm$0.06 & 0.07$\pm$0.05 & -20.0$\pm$2.1 & -20.2$\pm$2.1 \\
ASVspoof19-LA & 3.42$\pm$1.05 & 3.23$\pm$1.51 & \cellcolor{effL}0.34$\pm$0.12 & \cellcolor{effL}0.18$\pm$0.15 & -17.2$\pm$1.8 & -17.2$\pm$2.0 \\
ASVspoof21-DF & 3.30$\pm$1.26 & 2.98$\pm$1.27 & \cellcolor{effL}0.25$\pm$0.16 & \cellcolor{effL}0.11$\pm$0.09 & -17.3$\pm$1.8 & -17.5$\pm$2.0 \\
ASVspoof21-LA & \cellcolor{effM}3.20$\pm$1.13 & \cellcolor{effM}2.56$\pm$1.29 & \cellcolor{effL}0.32$\pm$0.16 & \cellcolor{effL}0.13$\pm$0.14 & -17.4$\pm$1.9 & -17.0$\pm$1.9 \\
ASVspoof5 & 7.88$\pm$3.04 & 7.99$\pm$2.75 & 0.10$\pm$0.07 & 0.08$\pm$0.07 & -19.1$\pm$3.4 & -20.7$\pm$4.9 \\
CFAD & \cellcolor{effL}5.46$\pm$2.72 & \cellcolor{effL}3.27$\pm$1.52 & 0.26$\pm$0.14 & 0.22$\pm$0.15 & -29.5$\pm$6.6 & -28.8$\pm$10.1 \\
DSD-Corpus & \cellcolor{effL}7.85$\pm$4.51 & \cellcolor{effL}4.83$\pm$2.76 & \cellcolor{effL}0.31$\pm$0.18 & \cellcolor{effL}0.10$\pm$0.11 & -22.7$\pm$4.0 & -22.1$\pm$4.4 \\
EchoFake & 6.11$\pm$1.61 & 5.36$\pm$2.10 & 0.31$\pm$0.12 & 0.26$\pm$0.12 & -23.4$\pm$1.3 & -23.1$\pm$1.4 \\
FakeOrReal & \cellcolor{effL}5.22$\pm$2.21 & \cellcolor{effL}2.34$\pm$0.83 & 0.15$\pm$0.16 & 0.19$\pm$0.14 & \cellcolor{effM}-23.4$\pm$5.2 & \cellcolor{effM}-20.2$\pm$3.1 \\
HAV-DF & 15.85$\pm$3.90 & 15.21$\pm$3.28 & 0.12$\pm$0.08 & 0.09$\pm$0.09 & -21.4$\pm$3.5 & -21.0$\pm$3.4 \\
In-The-Wild & 3.78$\pm$2.78 & 5.22$\pm$3.97 & 0.18$\pm$0.11 & 0.14$\pm$0.09 & \cellcolor{effM}-25.3$\pm$5.1 & \cellcolor{effM}-28.4$\pm$4.1 \\
LibriSeVoc & 9.52$\pm$4.19 & 9.45$\pm$4.19 & 0.07$\pm$0.05 & 0.08$\pm$0.05 & -24.1$\pm$2.6 & -24.3$\pm$2.6 \\
MLAAD+M-AILABS & 7.41$\pm$2.96 & 7.25$\pm$4.68 & \cellcolor{effL}0.22$\pm$0.08 & \cellcolor{effL}0.13$\pm$0.09 & \cellcolor{effM}-26.4$\pm$2.5 & \cellcolor{effM}-23.7$\pm$4.5 \\
ODSS & 2.96$\pm$0.94 & 3.23$\pm$1.08 & 0.14$\pm$0.15 & 0.16$\pm$0.17 & -22.9$\pm$0.3 & -22.9$\pm$0.3 \\
ReplayDF & 8.69$\pm$2.50 & 9.55$\pm$3.59 & 0.19$\pm$0.07 & 0.21$\pm$0.12 & -25.2$\pm$9.3 & -25.2$\pm$9.3 \\
SceneFake & 3.42$\pm$1.05 & 3.39$\pm$1.03 & 0.07$\pm$0.13 & 0.07$\pm$0.13 & -17.3$\pm$1.9 & -17.5$\pm$1.9 \\
SONAR & \cellcolor{effM}8.62$\pm$5.09 & \cellcolor{effM}5.56$\pm$2.59 & \cellcolor{effL}0.06$\pm$0.05 & \cellcolor{effL}0.13$\pm$0.07 & \cellcolor{effL}-24.3$\pm$2.5 & \cellcolor{effL}-21.1$\pm$4.9 \\
WaveFake+LJSpeech & 6.57$\pm$2.19 & 6.06$\pm$2.32 & 0.06$\pm$0.04 & 0.07$\pm$0.04 & \cellcolor{effM}-23.2$\pm$1.3 & \cellcolor{effM}-24.1$\pm$1.3 \\
\bottomrule
\end{tabular}
\caption{Per-class mean$\pm$std for the main features. Shading marks class discrepancies by effect size (Cohen's $d$): \colorbox{effM}{medium, $|d|\ge0.5$} and \colorbox{effL}{large, $|d|\ge0.8$}.}
\label{tab:meanstd}
\end{table*}

\begin{table*}[t]\centering\small
\begin{tabular}{llrrrrrr}
\toprule
Corpus & Class & $n$ & \multicolumn{4}{c}{Classified fake @0.5 [\%]} & Score drift \\
\cmidrule(lr){4-7}
 & & & 4\,s & 2\,s & 1.5\,s & 1\,s & (4\,s$\rightarrow$1\,s) \\
\midrule
ADD2023 & real & 959 & 4.8 & 3.4 & 4.2 & 6.4 & +3.6 \\
ArA-DF-2026 & real & 1000 & 3.7 & 5.0 & 7.0 & 10.5 & +7.3 \\
ArcticEcho & real & 707 & 0.1 & 0.0 & 0.1 & 2.0 & +2.5 \\
ASVspoof21-DF & real & 989 & 0.7 & 1.3 & 3.5 & 7.8 & +7.7 \\
ASVspoof5 & real & 989 & 10.4 & 13.2 & 15.9 & 21.9 & \textbf{+11.5} \\
CFAD & real & 987 & 0.0 & 0.2 & 0.4 & 2.1 & +3.1 \\
CommonVoice (bona) & real & 983 & 2.1 & 4.8 & 8.9 & \textbf{20.1} & \textbf{+19.1} \\
DSD-Corpus & real & 1000 & 0.1 & 0.8 & 1.3 & 3.5 & +4.4 \\
EchoFake & real & 949 & 21.5 & 26.6 & 30.9 & \textbf{40.9} & \textbf{+20.9} \\
In-The-Wild & real & 998 & 1.5 & 3.0 & 3.5 & 6.5 & +6.2 \\
LibriSeVoc & real & 999 & 0.7 & 1.3 & 2.9 & 9.2 & +9.2 \\
SONAR & real & 1000 & 0.1 & 1.1 & 3.0 & 8.7 & +8.9 \\
\midrule
\textit{Mean} & real & 11560 & 3.8 & 5.1 & 6.8 & 11.6 & +8.7 \\
\midrule\midrule
ADD2023 & fake & 1000 & 96.1 & 95.8 & 93.8 & 92.6 & -4.7 \\
ArA-DF-2026 & fake & 1000 & 100.0 & 99.9 & 100.0 & 99.3 & -1.1 \\
ASVspoof21-DF & fake & 1000 & 97.1 & 97.7 & 97.2 & 97.4 & +0.5 \\
ASVspoof5 & fake & 982 & 95.7 & 96.7 & 96.7 & 97.0 & +0.4 \\
CFAD & fake & 995 & 79.2 & 86.4 & 88.7 & 89.1 & +8.4 \\
DSD-Corpus & fake & 998 & 98.1 & 96.0 & 95.5 & 94.4 & -4.1 \\
EchoFake & fake & 980 & 89.5 & 82.1 & 79.9 & 80.9 & -9.5 \\
In-The-Wild & fake & 999 & 100.0 & 100.0 & 99.9 & 100.0 & -0.2 \\
LibriSeVoc & fake & 999 & 99.5 & 100.0 & 99.7 & 99.2 & -0.4 \\
SONAR & fake & 858 & 99.4 & 99.4 & 99.0 & 98.5 & -1.0 \\
\midrule
\textit{Mean} & fake & 9811 & 95.5 & 95.4 & 95.0 & 94.8 & -1.2 \\
\bottomrule
\end{tabular}
\caption{Commercial-detector truncation probe on the 12 corpora not in its training data: share of clips classified fake at each retained length, and mean per-clip change in fake-score (0--100 scale; $+$ toward fake) from 4\,s to 1\,s; bold marks the largest effects.}
\label{tab:truncfull}
\end{table*}

\begin{table*}[t]\centering\small
\begin{tabular}{lrcccccl}
\toprule
Dataset & $n$ & Content & Style & Topic & Word count & Speech rate & Lang. \\
\midrule
ADD2023 & 20,000 & \textbf{23.5} & -- & -- & 47.1 & 41.9 & zh \\
ArA-DF-2026 & 20,000 & 48.1 & 49.8 & 49.8 & 49.4 & 43.1 & ar \\
ArcticEcho & 20,000 & 40.9 & 41.7 & 40.6 & 49.7 & 38.4 & en \\
ASVspoof19-LA & 20,000 & 39.5 & 41.6 & 42.4 & 41.6 & \textbf{28.6} & en \\
ASVspoof21-DF & 20,000 & \textbf{27.2} & \textbf{30.9} & \textbf{28.2} & 43.0 & \textbf{30.8} & en \\
ASVspoof21-LA & 20,000 & \textbf{32.3} & 37.6 & \textbf{34.5} & 46.2 & \textbf{25.0} & en \\
ASVspoof5 & 20,000 & 35.3 & 40.6 & 36.9 & 43.9 & 43.5 & en \\
CFAD & 20,000 & \textbf{30.3} & -- & -- & 49.4 & \textbf{30.0} & zh \\
DSD-Corpus & 20,000 & \textbf{19.3} & 37.3 & \textbf{34.4} & 36.0 & 39.2 & en \\
EchoFake & 20,000 & 48.5 & 48.7 & 48.9 & 49.5 & 37.1 & en \\
FakeOrReal & 20,000 & \textbf{9.6} & \textbf{15.5} & \textbf{16.5} & \textbf{22.0} & 43.0 & en \\
HAV-DF & 433 & 36.6 & 41.3 & 39.9 & 44.3 & 40.4 & en \\
In-The-Wild & 20,000 & \textbf{21.7} & \textbf{30.5} & \textbf{22.9} & 37.8 & 36.6 & en \\
LibriSeVoc & 20,000 & 38.8 & 41.9 & 39.5 & 49.7 & 49.1 & en \\
MLAAD+M-AILABS & 4,610 & 46.4 & 47.4 & 46.4 & 48.0 & 40.5 & en \\
ODSS$^{\parallel}$ & 20,000 & 38.3 & 46.7 & 38.9 & 46.6 & 45.8 & en \\
ReplayDF & 20,000 & 46.4 & 49.2 & 46.4 & 47.2 & 41.4 & fr \\
SceneFake$^{\parallel}$ & 20,000 & 47.1 & 48.9 & 47.3 & 49.4 & 48.8 & en \\
SONAR & 3,944 & \textbf{9.0} & \textbf{15.4} & \textbf{10.4} & \textbf{25.2} & \textbf{31.9} & en \\
WaveFake+LJSpeech$^{\parallel}$ & 20,000 & 43.7 & 45.6 & 44.5 & 44.0 & 46.8 & en \\
\midrule
\textit{Mean} & & 34.1 & 39.5 & 37.1 & 43.5 & 39.1 & \\
\bottomrule
\end{tabular}
\caption{Transcript-based EERs per corpus: full bag-of-words (Content), function words only (Style), content words only (Topic), transcript word count, and speech rate (words per second); Lang.\ is the majority whisper-detected language of the real class. $^{\parallel}$: parallel-text corpora, whose real and fake sides read the same text; their residual separability bounds the ASR-error channel. Style/Topic use word-level vocabularies and are not defined for the character-$n$-gram (Mandarin) corpora.}
\label{tab:contentmatrix}
\end{table*}

\begin{table*}[t]\centering\small
\begin{tabular}{lrcc}
\toprule
Dataset & $n$ & Scalars only & Scalars + content \\
\midrule
ADD2023 & 20,000 & 25.9 & 17.1 \\
ArA-DF-2026 & 20,000 & 14.6 & 14.6 \\
ArcticEcho & 20,000 & 26.6 & 25.6 \\
ASVspoof19-LA & 20,000 & 25.7 & 25.5 \\
ASVspoof21-DF & 20,000 & 24.6 & 23.3 \\
ASVspoof21-LA & 20,000 & 18.6 & 18.6 \\
ASVspoof5 & 20,000 & 41.1 & 32.4 \\
CFAD & 20,000 & 20.6 & 19.8 \\
DSD-Corpus & 20,000 & 12.5 & \textbf{9.9} \\
EchoFake & 20,000 & 23.5 & 23.5 \\
FakeOrReal & 19,995 & 12.7 & \textbf{6.7} \\
HAV-DF & 433 & 39.8 & 38.8 \\
In-The-Wild & 20,000 & 26.0 & 17.3 \\
LibriSeVoc & 20,000 & 37.8 & 34.7 \\
MLAAD+M-AILABS & 4,610 & \textbf{8.4} & \textbf{8.4} \\
ODSS & 20,000 & 35.2 & 27.6 \\
ReplayDF & 20,000 & 27.9 & 27.5 \\
SceneFake & 20,000 & 48.3 & 47.6 \\
SONAR & 3,943 & \textbf{9.7} & \textbf{4.2} \\
WaveFake+LJSpeech & 20,000 & 36.3 & 36.0 \\
\bottomrule
\end{tabular}
\caption{Combined trivial-feature classifier (logistic regression, nested 5-fold cross-validation): duration, leading/trailing silence, silence ratio, loudness and speech rate (Scalars), plus the transcript score (+ content). Bold: single-digit EER.}
\label{tab:combo}
\end{table*}

\begin{table}[t]\centering\small
\setlength{\tabcolsep}{4pt}
\begin{tabular}{llrrrr}
\toprule
Dataset & Metric & $n$ & Real & Spoof & Overall \\
\midrule
ArcticEcho & WER & 19,903 & 7.5 & 8.8 & 8.2 \\
CFAD & CER & 19,994 & 11.7 & 25.2 & 17.1 \\
EchoFake$^{\dagger}$ & WER & 10,048 & 15.2 & -- & 104.2 \\
LibriSeVoc & WER & 20,000 & 2.0 & 2.3 & 2.1 \\
MLAAD+M-AILABS & WER & 19,975 & 6.1 & 25.4 & 16.1 \\
ODSS & WER & 20,000 & 3.7 & 11.2 & 7.5 \\
ReplayDF & WER & 20,000 & 7.4 & 15.4 & 11.3 \\
SONAR & WER & 2,270 & 2.3 & -- & 2.3 \\
WaveFake+LJSpeech & WER & 18,656 & 3.7 & 4.8 & 4.2 \\
\bottomrule
\end{tabular}
\caption{Transcription quality of Whisper large-v3-turbo against ground-truth text, per class, on the nine corpora that publish reference transcripts (word error rate; character error rate for Mandarin). Real-speech transcription is accurate throughout; synthetic speech transcribes worse on some corpora, but where text is truly parallel (WaveFake) the gap is small. $^{\dagger}$EchoFake fake references are the synthesis inputs before replay re-recording, so its fake rate is not comparable.}
\label{tab:wer}
\end{table}

\begin{table*}[t]\centering\small
\setlength{\tabcolsep}{4pt}
\begin{tabular}{@{}l rrrrr rr@{}}
\toprule
& \multicolumn{5}{c}{common clean-FPR operating point} & \multicolumn{2}{c}{own EER thr.} \\
\cmidrule(lr){2-6}\cmidrule(l){7-8}
Training set & 0.2\% & 0.5\% & 1\% & 2\% & 5\% & FPR$_{\text{f}}$ & FPR$_1$ \\
\midrule
raw              & 4.7$\pm$1.5 & 12.9$\pm$2.1 & 23.4$\pm$4.4 & 36.7$\pm$7.7  & 59.0$\pm$13.8 & 0.1 & 3.1$\pm$1.8 \\
size control     & 4.9$\pm$1.1 & 13.5$\pm$4.2 & 25.2$\pm$9.9 & 39.2$\pm$15.5 & 60.0$\pm$20.4 & 0.2 & 4.1$\pm$2.2 \\
duration-matched & 2.0$\pm$1.0 & 4.1$\pm$1.4  & 6.6$\pm$3.1  & 12.3$\pm$10.2 & 25.7$\pm$25.7 & 0.6 & 3.7$\pm$1.5 \\
\midrule
removed by matching & 56\% & 68\% & 72\% & 66\% & 56\% & & \\
\bottomrule
\end{tabular}
\caption{\rev{Shortcut vs.\ evidence loss across operating points (main-paper Table~4). FPR (\%) of FakeOrReal real test clips cut to 1\,s, mean$\pm$sd over 3 architectures $\times$ 3 seeds, with each model's threshold set to the given FPR on full-length real clips. \emph{Removed by matching}: $1-\text{FPR}_1^{\text{matched}}/\text{FPR}_1^{\text{raw}}$. The last two columns use each model's own EER threshold, as in main-paper Table~3: there the duration-matched models start from a higher clean FPR (FPR$_{\text{f}}$), so their 1\,s FPR is not comparable across training sets.}}
\label{tab:sweep}
\end{table*}

\begin{table}[t]\centering\small
\setlength{\tabcolsep}{3pt}
\begin{tabular}{@{}llr r rrrr@{}}
\toprule
& & & & \multicolumn{4}{c}{FPR at retained length (common 1\% op.)} \\
\cmidrule(l){5-8}
Training set & Model & Seed & EER & 1\,s & 2\,s & 3\,s & 4\,s \\
\midrule
raw & AASIST & 202 & 0.16 & 28.9 & 2.6 & 1.1 & 1.0 \\
raw & AASIST & 203 & 0.19 & 24.1 & 3.4 & 1.3 & 1.1 \\
raw & AASIST & 204 & 0.20 & 25.0 & 2.2 & 1.1 & 0.9 \\
raw & Nes2Net & 202 & 0.03 & 17.5 & 3.0 & 1.4 & 1.1 \\
raw & Nes2Net & 203 & 0.12 & 18.4 & 2.2 & 1.2 & 1.0 \\
raw & Nes2Net & 204 & 0.10 & 25.0 & 4.0 & 1.5 & 1.1 \\
raw & TCM-ADD & 202 & 0.14 & 24.1 & 2.9 & 1.2 & 0.9 \\
raw & TCM-ADD & 203 & 0.04 & 29.4 & 3.2 & 1.4 & 1.1 \\
raw & TCM-ADD & 204 & 0.09 & 18.5 & 3.4 & 1.4 & 1.1 \\
\midrule
size control & AASIST & 202 & 0.17 & 41.3 & 2.9 & 1.1 & 1.0 \\
size control & AASIST & 203 & 0.29 & 37.5 & 3.1 & 1.3 & 1.0 \\
size control & AASIST & 204 & 0.26 & 27.0 & 3.5 & 1.3 & 1.1 \\
size control & Nes2Net & 202 & 0.14 & 12.6 & 2.3 & 1.1 & 1.0 \\
size control & Nes2Net & 203 & 0.20 & 16.8 & 2.8 & 1.2 & 1.0 \\
size control & Nes2Net & 204 & 0.04 & 16.6 & 2.8 & 1.4 & 1.1 \\
size control & TCM-ADD & 202 & 0.16 & 31.6 & 3.0 & 1.4 & 1.1 \\
size control & TCM-ADD & 203 & 0.17 & 23.4 & 3.4 & 1.4 & 1.1 \\
size control & TCM-ADD & 204 & 0.03 & 19.7 & 3.3 & 1.4 & 1.1 \\
\midrule
duration-matched & AASIST & 202 & 0.24 & 5.2 & 1.6 & 0.9 & 0.9 \\
duration-matched & AASIST & 203 & 0.27 & 8.0 & 2.3 & 1.2 & 1.1 \\
duration-matched & AASIST & 204 & 0.36 & 13.5 & 2.3 & 1.1 & 1.0 \\
duration-matched & Nes2Net & 202 & 0.46 & 6.1 & 2.0 & 1.1 & 1.0 \\
duration-matched & Nes2Net & 203 & 0.68 & 5.1 & 1.4 & 0.8 & 0.9 \\
duration-matched & Nes2Net & 204 & 0.20 & 8.3 & 1.7 & 1.0 & 0.9 \\
duration-matched & TCM-ADD & 202 & 1.15 & 3.2 & 0.8 & 0.6 & 0.7 \\
duration-matched & TCM-ADD & 203 & 0.43 & 4.4 & 1.5 & 0.9 & 0.8 \\
duration-matched & TCM-ADD & 204 & 1.28 & 5.4 & 1.9 & 0.9 & 0.7 \\
\bottomrule
\end{tabular}
\caption{\rev{Per-run results behind main-paper Table~4. EER: clean FakeOrReal test EER (\%). FPR (\%) of real test clips truncated to their leading 1--4\,s, with each model's threshold set to 1\% FPR on full-length real clips.}}
\label{tab:evidencerun}
\end{table}

\begin{table*}[t]\centering\small
\setlength{\tabcolsep}{4pt}
\begin{tabular}{@{}ll r r rr rrr@{}}
\toprule
Training set & Model & $n$ & EER & FPR$_1$ & range & FPR$_2$ & FPR$_3$ & FPR$_4$ \\
\midrule
FoR raw & AASIST & 3 & 0.18 & 26.0$\pm$2.6 & 24.1--28.9 & 2.7 & 1.2 & 1.0 \\
 & Nes2Net & 3 & 0.08 & 20.3$\pm$4.1 & 17.5--25.0 & 3.1 & 1.4 & 1.1 \\
 & TCM-ADD & 3 & 0.09 & 24.0$\pm$5.5 & 18.5--29.4 & 3.2 & 1.3 & 1.0 \\
 & \emph{all} & 9 & 0.12 & 23.4$\pm$4.4 & 17.5--29.4 & 3.0 & 1.3 & 1.0 \\
\midrule
FoR duration-matched & AASIST & 3 & 0.29 & 8.9$\pm$4.2 & 5.2--13.5 & 2.1 & 1.1 & 1.0 \\
 & Nes2Net & 3 & 0.45 & 6.5$\pm$1.6 & 5.1--8.3 & 1.7 & 1.0 & 0.9 \\
 & TCM-ADD & 3 & 0.95 & 4.3$\pm$1.1 & 3.2--5.4 & 1.4 & 0.8 & 0.7 \\
 & \emph{all} & 9 & 0.56 & 6.6$\pm$3.1 & 3.2--13.5 & 1.7 & 1.0 & 0.9 \\
\midrule
ASVspoof19-LA & AASIST & 8 & 2.96 & 20.5$\pm$8.8 & 8.9--33.1 & 1.6 & 1.1 & 1.0 \\
 & Nes2Net & 8 & 5.86 & 3.6$\pm$2.3 & 1.9--7.4 & 1.3 & 1.1 & 1.0 \\
 & TCM-ADD & 8 & 1.32 & 19.1$\pm$7.8 & 7.9--31.6 & 1.7 & 1.0 & 1.0 \\
 & \emph{all} & 24 & 3.38 & 14.4$\pm$10.2 & 1.9--33.1 & 1.6 & 1.0 & 1.0 \\
\bottomrule
\end{tabular}
\caption{\revp{Second training corpus. Detectors trained on ASVspoof19-LA (8 seeds per architecture) or on FakeOrReal (3 seeds), all tested on the FakeOrReal test set. $n$: number of models. EER: clean FakeOrReal test EER (\%), out of domain for ASVspoof19-LA training. FPR$_k$: false-positive rate (\%) on real test clips cut to their leading $k$\,s, at a threshold giving 1\% FPR on full-length real clips; mean$\pm$sd and range over models for $k=1$, mean for $k=2,3,4$.}}
\label{tab:asv19train}
\end{table*}

\begin{table}[t]\centering\small
\setlength{\tabcolsep}{4pt}
\begin{tabular}{@{}l rrrr@{}}
\toprule
& \multicolumn{2}{c}{leading 1\,s} & middle 1\,s & last 1\,s \\
\cmidrule(lr){2-3}
Training set & hard cut & 20\,ms fade & & \\
\midrule
raw              & 23.4$\pm$4.4 & 23.4$\pm$4.4 & 16.6$\pm$4.4 & 19.7$\pm$4.8 \\
size control     & 25.2$\pm$9.9 & 25.1$\pm$9.9 & 17.3$\pm$8.7 & 19.9$\pm$9.7 \\
duration-matched & 6.6$\pm$3.1  & 6.6$\pm$3.1  & 3.9$\pm$3.8  & 7.0$\pm$1.0 \\
\bottomrule
\end{tabular}
\caption{\revo{Cut-edge and window-position controls for main-paper Table~4. FPR (\%) of FakeOrReal real test clips reduced to 1\,s, at a threshold giving 1\% FPR on full-length real clips; mean$\pm$sd over 3 architectures $\times$ 3 seeds (last 1\,s: one seed, 3 models). Hard cut: leading 1\,s as in the main paper; 20\,ms fade: same window with a raised-cosine fade-out at the cut.}}
\label{tab:cutctrl}
\end{table}

\section{Reproducibility}
All feature extraction and analysis is deterministic. Random sampling (clip selection) and cross-validation use fixed seeds (0 for sampling, a fixed \texttt{random\_state} for stratified $k$-fold); the band-classifier EER is an exhaustive search with no randomness. Software: Whisper large-v3-turbo via faster-whisper~1.2.1, WebRTC-VAD (30\,ms frames, aggressiveness~2), silero-VAD, pyloudnorm (ITU-R BS.1770), and scikit-learn~1.7.1 (TF-IDF, logistic regression); feature caches are computed with NumPy~/~SciPy and soundfile/librosa. Model inference ran on a single NVIDIA H100 (80\,GB) under Debian~11; all scalar-feature and analysis code is CPU-only. The white-box detectors of main-paper Table~3 are one training run per configuration with a fixed random seed; main-paper Table~4 and Tables~S6, S7 and S9 use three seeds per architecture, and Table~S8 eight seeds per architecture for ASVspoof19-LA. Each model is trained on a single NVIDIA A100 (80\,GB); dataset splits are deterministic (md5 hash of the file path), so all probe comparisons are paired per file. The per-corpus bias tables are included in this supplementary material.

\end{document}